# Corticospinal excitability is associated with plasma Alzheimer’s disease biomarkers in cognitively unimpaired elderly

Giacomo Bertazzoli[1,2], Brice Passera[1,2], Julia H. Cho[3], Emma Ferry[1], Recep Ozdemir[1,2], Mouhsin M. Shafi[1,2], Stephanie S. Buss[1,2] and Peter J. Fried[1,2]

*Affiliations*

[1]Berenson-Allen Center for Noninvasive Brain Stimulation, Beth Israel Deaconess Medical Center and Harvard Medical School, Boston, MA, USA

[2]Department of Neurology, Harvard Medical School, Boston, MA, USA

[3]Department of Neurology, University of California San Francisco, San Francisco, CA, USA

*Corresponding authors:*

Giacomo Bertazzoli, Berenson-Allen Center for Noninvasive Brain Stimulation, Beth Israel Deaconess Medical Center and Harvard Medical School, Boston, MA, USA. Email: gbertazz@bidmc.harvard.edu ORCID: 0000-0003-1624-2576.

Peter J. Fried, Berenson-Allen Center for Noninvasive Brain Stimulation, Beth Israel Deaconess Medical Center and Harvard Medical School, Boston, MA, USA. Email: pfried@bidmc.harvard.edu ORCID: 0000-0001-6041-2996.

# Abstract

**Background:** Symptomatic Alzheimer’s disease (AD) is associated with cortical hyperexcitability, likely reflecting neuronal dysfunction. It is not known how early these alterations emerge and whether hyperexcitability could be marker of the impact of AD pathology on neuronal function before clinically detectable cognitive symptoms. We tested whether transcranial magnetic stimulation (TMS) measures of corticospinal excitability are associated with plasma AD biomarkers in cognitively unimpaired older adults.

**Methods:** We recruited 59 cognitively unimpaired adults aged 55 and older and related plasma biomarkers (Aβ42/Aβ40, %p-tau181, %p-tau217) to TMS measures of cortical excitability: resting motor threshold (rMT), input-output (I-O) curve, recruitment slope, and paired-pulse measures of intracortical inhibition and facilitation. Participants were stratified into high ($n=29$) and low ($n=30$) amyloid risk using a plasma Aβ42/Aβ40 $< 0.10$ cutoff.

**Results:** High amyloid risk was associated with a steeper recruitment slope and with waveform-dependent differences in rMT, the largest being lower rMT (higher excitability) with monophasic posterior-anterior stimulation. In exploratory analyses, greater %p-tau181 was associated with lower rMT and a higher rMT-normalized I-O curve asymptote, independently of amyloid risk, while greater %p-tau217 was associated with a higher I-O curve inflection point and, in the high-risk group, with less intracortical facilitation. After correction for multiple comparisons within each tau marker, only the association between %p-tau181 and the rMT-normalized I-O curve asymptote remained significant. No difference in intracortical inhibition between groups was detected with the paired-pulse protocols used.

**Conclusions:** Cognitively unimpaired does not necessarily equate to “neurophysiologically intact” as even sub-clinical levels of AD pathology, detectable through plasma, are associated with alterations in corticospinal excitability. The single-cohort cross-sectional design of this study along with the absence of confirmatory AD biomarkers are limitations that future studies should address. Nonetheless, these findings indicate that, in older adults without clinically detectable cognitive impairment, greater AD-related plasma biomarker burden is associated with measurable differences in motor cortical physiology, most evident in threshold-level corticospinal excitability, and support TMS as a non-invasive probe of the neurophysiological impact of AD pathology.

# Keywords

# Background

Alzheimer’s disease (AD) impairs neuronal function [1] through the accumulation of amyloid-β (Aβ) plaques and tau neurofibrillary tangles. Neuronal hyperexcitability has emerged as a central neurophysiological feature of AD [2–4]. At the molecular level, Aβ oligomers disrupt cholinergic, glutamatergic, and GABAergic neurotransmission [2,3,5,6], expressed as hyperactivity of individual neurons and hypersynchronization of neuronal ensembles in both animal models [7–9] and patients [4].

In humans, AD-related hyperexcitability has been reported across several systems. Subclinical epileptiform activity and seizures localize most often to the medial temporal lobe, among the earliest and most epileptogenic regions in AD [4,10,11]. Beyond it, fMRI studies show hyperactivation of the hippocampal formation and default mode network in individuals at increased AD risk and in early symptomatic AD [12,13], and animal studies indicate hyperexcitability extends to the sensorimotor network [7,8]. When and where cortical hyperexcitability fits into the human AD progression remains unestablished.

Aβ accumulation begins decades before symptoms [14], raising the possibility that hyperexcitability arises in the preclinical stage, when amyloid biomarkers are abnormal but tau remains largely confined to the medial temporal lobe and cognition is preserved. Amyloid-PET shows that fibrillar Aβ progresses from association cortices to primary motor and sensory areas only later [15,16], but it is insensitive to soluble oligomeric Aβ, which is synaptotoxic and may be present diffusely, including in motor regions, before fibrillar deposits are detectable [1,6,17]. Soluble oligomers could therefore alter motor cortex excitability even when fibrillar staging would not predict local involvement.

Because studying asymptomatic individuals previously required amyloid-PET or cerebrospinal fluid sampling, TMS studies of cortical excitability in AD have largely been restricted to symptomatic patients [18,19]. Plasma Aβ42/Aβ40, p-Tau181, and p-Tau217 [20,21] now allow cost-effective screening of cognitively unimpaired adults. In such adults, Aβ42/Aβ40 tracks future amyloid-PET positivity more closely than current plaque load and becomes abnormal before fibrillar deposits are detectable [22,23], so it can be used to stratify individuals by risk of future amyloid positivity [24,25].

In AD, evidence of hyperexcitability comes primarily from motor-evoked potentials (MEPs) elicited by TMS [26–29]. By varying pulse parameters and protocol, TMS probes distinct cortical circuits. Pharmacological TMS studies suggest that each measure might be preferentially sensitive to specific receptor system: (1) resting motor threshold (rMT), which reflects membrane excitability of the stimulated cortical neurons, to voltage-gated sodium channel function; (2) suprathreshold MEP amplitude and the input/output curve to glutamatergic transmission at AMPA receptors; (3) intracortical facilitation (ICF) to NMDA receptor function; (4) short-interval intracortical inhibition (SICI) to GABA-A receptors; and (5) long-interval intracortical inhibition (LICI) to GABA-B receptors [30–32]. Importantly, smaller contributions from multiple receptor systems are likely involved in each TMS measure. These measures, and the circuits they index, are summarized in Figure 1 and Table 1.

**Table 1. Summary of TMS measures of corticospinal excitability and their reported alterations in symptomatic Alzheimer’s disease (AD) compared with cognitively healthy controls (HC).**

| Measure | Pulse / ISI | Main pharmacological sensitivity | Symptomatic AD vs HC |
| --- | --- | --- | --- |
| **rMT**<br>*Resting motor threshold* | Single-pulse<br>*At motor threshold* | Voltage-gated $Na^+$ channels (primary)<br>*AMPA glutamatergic (minor)* | **↓ Lower in AD**<br>*Indicates cortical hyperexcitability* |
| **I/O curve & recruitment slope**<br>*Suprathreshold MEP recruitment* | Single-pulse, suprathreshold<br>*e.g., 30–100% MSO; 120–135% rMT* | AMPA glutamatergic<br>*Noradrenergic / cholinergic modulation* | **↑ Higher in AD**<br>*Steeper slope and larger suprathreshold MEPs* |
| **SICI**<br>*Short-interval intracortical inhibition* | Paired-pulse, ISI 1–5 ms<br>*Subthreshold conditioning + suprathreshold test* | GABA-A receptor | **↓ Reduced inhibition in AD**<br>*Less GABA-A-mediated inhibition (disinhibition)* |
| **ICF**<br>*Intracortical facilitation* | Paired-pulse, ISI 8–15 ms<br>*Subthreshold conditioning + suprathreshold test* | NMDA receptor<br>*Noradrenergic modulation* | **≈ Generally preserved**<br>*No consistent difference at the group level* |
| **LICI**<br>*Long-interval intracortical inhibition* | Paired-pulse, ISI 50–200 ms (typically 100 ms)<br>*Suprathreshold conditioning + suprathreshold test* | GABA-B receptor | **↓ Reduced inhibition in AD**<br>*Less GABA-B-mediated inhibition (disinhibition)* |

*Arrows: ↓ decreased, ↑ increased, ≈ comparable to controls.*

*Key references. Mechanisms: Ziemann et al. (2015); Paulus et al. (2008); Di Lazzaro et al. (2008); Kujirai et al. (1993); McDonnell et al. (2006). AD vs HC effects: Joseph et al. (2022) and Mimura et al. (2021), meta-analyses; D’Amelio & Rossini (2012) and Freitas et al. (2011), reviews.*

*Abbreviations: AD, Alzheimer's disease; AMPA, α-amino-3-hydroxy-5-methyl-4-isoxazolepropionic acid; GABA, γ-*

*aminobutyric acid; HC, healthy controls; ICF, intracortical facilitation; I/O, input/output; ISI, interstimulus interval; LICI, long-interval intracortical inhibition; MEP, motor evoked potential; MSO, maximum stimulator output; $Na^+$, sodium ion; NMDA, N-methyl-D-aspartate; rMT, resting motor threshold; SICI, short-interval intracortical inhibition; TMS, transcranial magnetic stimulation.*

These measures are altered in symptomatic AD, and altered motor cortex excitability is associated with worse cognition [5,26,28–30,32–34]. Threshold-level measures are the most consistently affected, while measures related to cortical inhibition are more variable across studies and might depend on the stage of the disease. Facilitation measures are usually preserved, although related phenomena such as LTP-like plasticity are usually impaired, indicating that the mapping between any single measure and a receptor system is not absolute.

We therefore hypothesize that hyperexcitability is present before clinically detectable cognitive impairment, and that TMS measures will be altered in cognitively unimpaired individuals with markers of elevated amyloid.

Because each TMS measure is preferentially sensitive to a different circuit and receptor system, we tested each separately and used the resulting pattern to identify which aspects of cortical neurophysiology are altered in the absence of clinically detectable cognitive impairment. Following the pattern reported in symptomatic AD, we predicted that elevated Aβ risk would be associated most robustly with excitatory measures (lower rMT, steeper I/O curve and recruitment slope), less consistently with the inhibitory measures SICI and LICI, and not with ICF. As an exploratory analysis, we tested the same measures against plasma tau phosphorylation (%p-Tau181 and %p-Tau217).

# Methods

## Participants and study design

We recruited 59 cognitively unimpaired adults, aged 55 years and older between March 2021 and April 2025 as part of an ongoing multi-study project investigating neurophysiology in individuals at risk of AD (BIDMC IRB# 2020P-000889 and 2020P-001152). Eligible participants were English-speaking, had completed at least an 8th-grade education, and scored ≥27 on the Mini-Mental State Examination (MMSE) [35], and had a Clinical Dementia Rating (CDR) [36] of 0, or a CDR of 0.5 only if impairment was limited to subjective complaints without objective cognitive deficits. All individuals provided written informed consent in accordance with ethical guidelines [37]. All procedures were approved by the Institutional Review Board at Beth Israel Deaconess Medical Center, Boston, MA, USA. Exclusion criteria encompassed a history of neurological conditions (such as seizures, stroke, or head trauma with lasting effects), diabetes, prior neurosurgery, major psychiatric illness, recent substance use disorders, significant microvascular disease on MRI (≥2 on Wahlund scale [38]), and contraindications to TMS [39,40], including metal implants or medications that could affect TMS outcomes. The study protocol involved separate visits: (1) eligibility screening and the collection of fasting blood samples for genetic, metabolic and AD biomarkers, and (2) one to six TMS assessments of corticospinal excitability based on the level of participation across studies. Demographic characteristics of the study population are summarized in Table 2. Methods are summarized in Figure 1. Participant flow across TMS sessions is shown in CONSORT diagram in Supplementary Figure 1.

# Blood-based biomarkers: Aβ42/Aβ40, %p-Tau181 and %p-Tau217

Fasting plasma was obtained to assess APOE genotype and quantify Aβ and tau isoforms, including Aβ42, Aβ40, p-tau181, non-p (np)-tau181, p-tau217, and np-tau217. Venous blood was drawn by a trained phlebotomist into EDTA plasma tubes (purple top), centrifuged to separate plasma (500 µL aliquots) from blood cells, and frozen at -80°C. Samples were batch-shipped on dry ice to $C_2N$ Diagnostics (St. Louis, MO, USA) and prepared and analyzed using their immunoprecipitation and liquid chromatography–mass spectrometry quantitative assay, PrecivityAD2™[41] Plasma ratios, including of Aβ42/Aβ40, %p-tau181 (p-tau181/np-tau181) and %p-tau217 (p-tau217/np-tau217) were used as quantitative surrogate biomarkers for AD neuropathology [20].

Primary predictor: Aβ42/Aβ40 ratio. The Aβ42/Aβ40 ratio was used as a marker of risk for cerebral Aβ accumulation. Aβ42 is the more aggregation-prone isoform and is preferentially sequestered into brain plaques, whereas Aβ40 serves as a normalization factor for total Aβ production [42,43]. Lower plasma Aβ42/Aβ40 ratios therefore reflect ongoing Aβ42 deposition and indicate higher risk of brain amyloid burden [44]. Plasma Aβ42/Aβ40 measured with mass spectroscopy identifies amyloid PET positivity with an area under the curve of approximately 0.87 in cognitively unimpaired adults [23]. Among cognitively unimpaired adults, the Aβ42/Aβ40 ratio more closely tracks future Aβ positivity on PET than current cerebral plaque load [22], consistent with the idea that soluble Aβ accumulates before fibrillar deposits form. For this reason, we treated Aβ42/Aβ40 as a binary risk classifier rather than a continuous measure. A categorical approach is further supported by the curvilinear relationship between plasma and brain amyloid, which loses sensitivity at higher burden [23]. Given that even subclinical Aβ elevations have been associated with neural dysfunction [14], we adopted an inclusive threshold of Aβ42/Aβ40 < 0.10 to identify individuals with above-normal Aβ burden, including those falling short of formal Aβ-positivity criteria. Thresholds for Aβ42/Aβ40 vary substantially across assays and no consensus value has been established, with published cutoffs spanning 0.084 to 0.17 [43]. Our threshold was selected to match Rissman and colleagues [23], who analyzed samples using the same mass spectrometry assay (C2N Diagnostics, St. Louis, MO, U.S.)[45,46] in a demographically similar sample of cognitively unimpaired older adults drawn from the AHEAD study [47].

Exploratory predictors: %p-Tau181 and %p-Tau217. We assessed plasma tau pathology using the ratios of phosphorylated to non-phosphorylated tau at two sites: %p-Tau181 and %p-Tau217. Tau hyperphosphorylation is triggered by Aβ pathology and rises before neurofibrillary tangle formation and neurodegeneration [48]. Consistent with this temporal sequence, both plasma p-Tau181 and p-Tau217 in cognitively unimpaired and early-symptomatic populations correlate more strongly with amyloid PET than with tau PET [25,49] ; their associations with tau PET become more prominent later in the disease continuum, as tangle pathology spreads [25]. The two markers differ primarily in their specificity and dynamic range. Plasma p-Tau181 rises early but is also elevated in non-AD conditions involving neuronal stress or axonal injury, making it sensitive but less AD-specific [20,21]. Plasma p-Tau217 shows greater specificity for AD pathology and a wider dynamic range across the disease continuum, with higher discriminative accuracy for amyloid and tau PET status [25,50,51]. In the present cognitively unimpaired sample, we therefore interpret both %p-Tau181 and %p-Tau217 primarily as indices of the Aβ-driven tau phosphorylation cascade rather than as direct measures of neurofibrillary tangle burden, which in this population remains largely confined to the medial temporal lobe and does not yet involve sensorimotor cortex [25]. The implications of this distinction for interpreting tau-related associations with cortical excitability are discussed further below. We did not define groups using a threshold for clinically significant amyloid positivity, for example the Amyloid Probability Score 2 [41], because in a cognitively unimpaired sample this criterion would have produced markedly unbalanced groups and would have precluded examining the effect of subthreshold Aβ burden.

## TMS visit: rMT, I/O curve, Recruitment slope, SICI, LICI and ICF

Participants underwent a TMS session to assess corticospinal excitability. TMS was delivered using a Cool B65 figure-of-eight coil and MagPro X100 system (MagVenture, Farum, Denmark), with coil positioning guided by infrared-based frameless neuronavigation (Brainsight; Rogue Research, Montreal, Canada) co-registered to each participant's T1-weighted MRI. MEPs were recorded from the right first dorsal interosseous (FDI) and abductor pollicis brevis (APB) muscles using surface electromyography. After determining the motor hotspot, defined as the location that elicited a relatively isolated abduction of the index finger coupled with MEPs that were consistently larger in FDI than APB, the following measures were obtained (See Table 1 and Figure 1 for a summary of the TMS measures and their meaning [5,28–32]. Further details on recording setup and stimulation parameters are reported in the Supplementary Methods).

**Resting motor threshold (rMT, see Figure 1A)** was determined for three stimulation waveforms: monophasic posterior-anterior (PA), biphasic anterior-posterior to posterior-anterior (AP-PA), and biphasic posterior-anterior to anterior-posterior (PA-AP). For all waveforms, rMT was defined as the lowest stimulator output eliciting an MEP $\geq 50$ μV in at least 5 of 10 trials [39,40]. Full methodological details are provided in Supplementary Methods.

**Corticospinal recruitment** was characterized with three approaches: (i) a formal input/output (I/O) curve (30-100% MSO in steps of 10 with 10 pulses per step in a pseudorandom order) fitted with a four-parameter Boltzmann function using raw stimulation intensities (% MSO), from which we extracted the Inflection Point, Maximal Slope (the slope at the inflection point, also known as Peak Slope) and Upper Asymptote (Figure 1B); (ii) an rMT-normalized I/O curve, with intensities expressed as %MSO/rMT, to which a four-parameter Boltzmann function was also fitted to extract the same parameters on a threshold-corrected scale [52,53] (Figure 1B); and (iii) a corticospinal recruitment slope, computed as the rate of change in MEP amplitude between 120% and 135% rMT (Figure 1C). This window was chosen based on a recent study from our group, in which the 120% to 150% rMT range of the I/O curve best separated patients with biomarker-confirmed early AD from healthy older adults [54]. 120% rMT reliably elicits MEPs and 135% rMT remains within the stimulator range for most participants. Overall, a corticospinal recruitment slope at these intensities provides a model-free estimate of early suprathreshold recruitment, based on 120 MEPs per intensity, compared with 10 per step in the formal I/O curve, which was sampled at fixed %MSO steps and therefore covered the suprathreshold range differently across participants. Full methodological details are provided in Supplementary Methods.

**Paired-pulse TMS** was delivered using monophasic PA pulses at the motor hotspot. SICI (Figure 1D) was assessed with an interstimulus interval (ISI) of 3 ms, a conditioning stimulus (CI) at 80% rMT and a test stimulus (TI) at 120% rMT; ICF (Figure 1E) with an ISI of 12 ms, a CI of 80% rMT and a TI of 120% rMT; and LICI (Figure 1F) with an ISI of 100 ms, both a CI and TI of 120% rMT [30,55,56]. All paired-pulse measures were expressed as a percentage of the unconditioned MEP. Full methodological details are provided in Supplementary Methods.

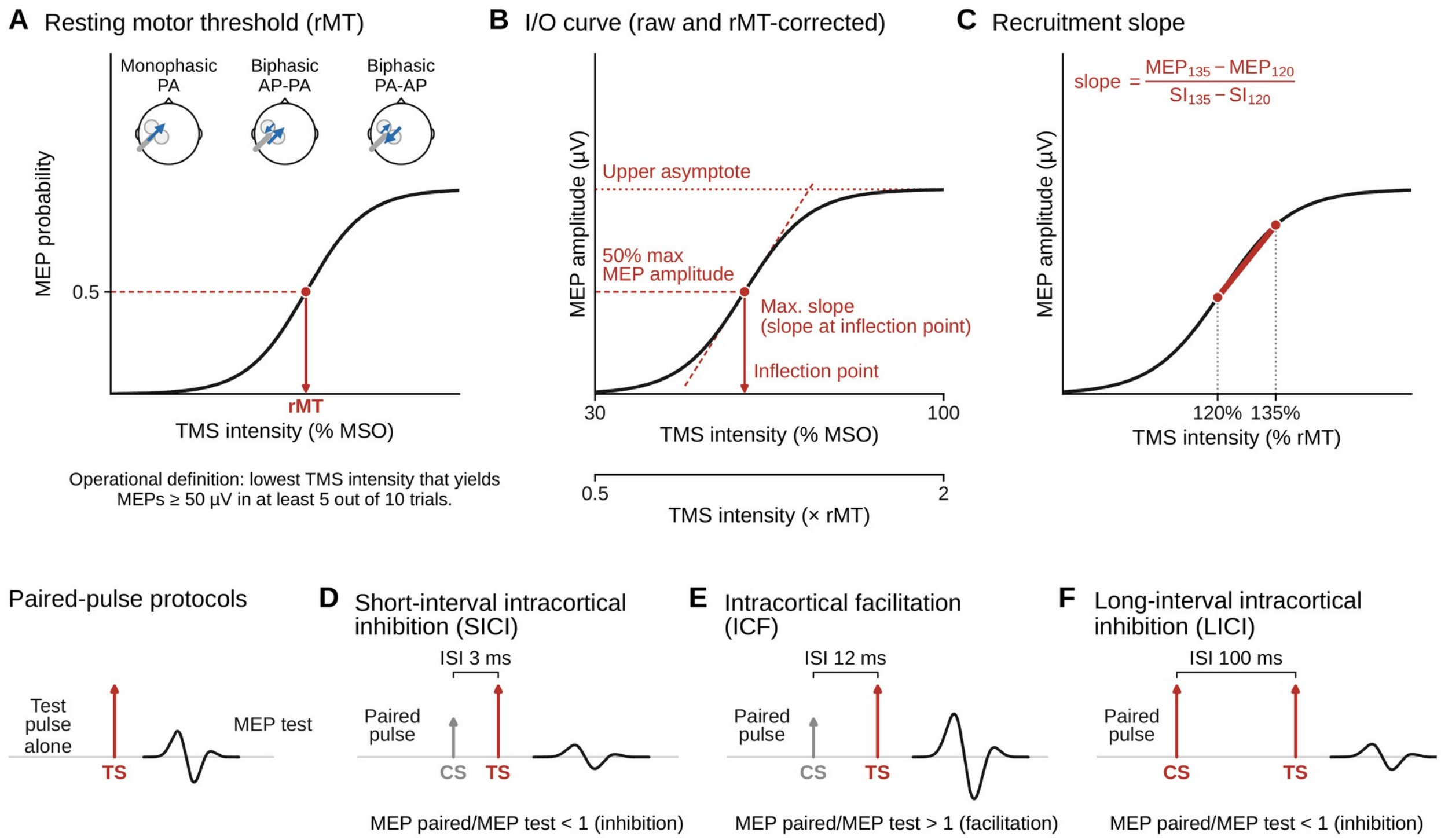

Figure 1: Schematic illustration of transcranial magnetic stimulation (TMS)-derived corticospinal excitability measures. (A) Resting motor threshold (rMT). The probability of eliciting a motor evoked potential (MEP) is plotted as a function of TMS intensity, expressed as percentage of maximum stimulator output (% MSO). Operationally, rMT is the lowest stimulator output yielding a MEP of at least 50 µV in at least 5 of 10 consecutive trials. rMT was collected using three different waveforms, targeting different neuronal circuits: monophasic posterior-anterior (PA), biphasic anterior-posterior to posterior-anterior (AP-PA), and biphasic posterior-anterior to anterior-posterior (PA-AP). (B) Input/output (I/O) curve. MEP amplitude is plotted as a function of TMS intensity, with intensity expressed either in raw units (% MSO) or normalised to each participant’s individual rMT (multiples of rMT). A four-parameter Boltzmann function is fitted, from which three parameters are extracted: the upper asymptote (maximum MEP amplitude), the inflection point (intensity at half-maximal MEP amplitude), and the maximum slope (steepest rate of change of MEP amplitude with intensity). (C) Recruitment slope. A direct estimate of corticospinal recruitment computed from MEPs elicited at 120% and 135% of rMT, calculated as the change in MEP amplitude divided by the change in stimulation intensity (SI): slope = $(MEP_{135} - MEP_{120}) / (SI_{135} - SI_{120})$, with MEP values expressed as geometric means. (D) Short-interval intracortical inhibition (SICI): a subthreshold conditioning stimulus (CS) 3 ms before a suprathreshold test stimulus (TS). (E) Intracortical facilitation (ICF): a subthreshold CS 12 ms before a suprathreshold TS. (F) Long-interval

intracortical inhibition (LICI): two suprathreshold pulses with an interstimulus interval (ISI) of 100 ms. For all paired-pulse measures (SICI, ICF, LICI), the conditioned MEP is expressed as a percentage of the unconditioned MEP; values below 100% indicate net inhibition and values above 100% indicate net facilitation.

## Statistical Analysis

All statistical analyses were conducted in R version 4.4.2 [57]. We summarized below the statistical approach for (1) our primary aim on the impact of Aβ blood-based biomarkers and (2) our exploratory aim on the impact of p-Tau biomarkers, on cortical excitability measures. Full methodological details are provided in Supplementary Methods.

**Sample size.** With $\alpha = 0.05$, 59 participants provide 80% power to detect at least a medium-sized effect ($R^2$ or $\eta^2 \geq 0.12$) for the primary aim relating corticospinal excitability to plasma Aβ42/Aβ40, while tau analyses were designated as exploratory and not powered a priori. Because the analyses reported here combine TMS data from two parent projects, the number of assessments per participant varies by outcome measure (e.g., up to three sessions for monophasic PA rMT and for paired-pulse measures, and up to six for biphasic rMT; Supplementary Table 1). The linear mixed models used for the primary aim draw on all available data, improving the precision of within-participant estimates through repeated sampling.

### Primary Aim: Assess the Impact of Aβ42/Aβ40 levels on Corticospinal Excitability

Participants were stratified into high and low risk of brain Aβ (*Aβ risk*) using a plasma Aβ42/Aβ40 threshold of 0.10 [23]. We tested the relationship between *Aβ risk* and TMS measures using separate linear mixed models (for rMTs, binned I/O curves, and ppTMS), or linear models (for recruitment slope and I/O curve parameters) with backward elimination ($\alpha = 0.05$). Models included *Aβ risk* as the main predictor, which was protected from elimination, i.e., backward elimination removed only covariates and interaction terms with $p \geq 0.05$. Additional demographic predictors were *age*, *sex*, *APOE ε4 status*, and health indices such as *body mass index (BMI)*, *glycated hemoglobin (hemoglobin A1c, HBA1C)*, *homeostatic model assessment of insulin resistance (HOMA-IR)* and *resting heart rate*. Analysis of rMTs included the interaction *Aβ risk * waveform* and binned I/O curves included *Aβ risk * MSO/RMT*. Coil-to-cortex distance (CCD, see Supplementary Methods for details) was included as a covariate for rMT models. All continuous predictors were standardized. Model terms were tested with Type III F-tests, with Satterthwaite degrees of freedom for the linear mixed models. Aβ risk was the primary predictor. To investigate what drives the effect, significant interactions were followed up by sensitivity post-hoc analysis comparing the model’s estimated marginal means.

## Exploratory Aim: Assess the Impact of %p-Tau181 and %p-Tau217 levels on Corticospinal Excitability

We tested association of %p-Tau181 and %p-Tau217 with the TMS measures using the same modeling framework. Each plasma p-Tau biomarker served as the main predictor in interaction with *Aβ risk*. Because these analyses were exploratory, the p values of the tau terms and of their interactions with Aβ risk are reported both uncorrected and corrected for multiple comparisons with the false discovery rate (FDR) procedure [58], separately for %p-Tau181 and %p-Tau217 (12 and 15 tests across the final models). Post hoc comparisons are reported as estimates with 95% CI.

Depending on each participant's involvement across the two studies, the number of assessments was 1–3 for monophasic PA rMT, 1–6 for biphasic rMT, and 1–3 for paired-pulse measures (Supplementary Table 1). When multiple observations were present, a random intercept for each participant was added in the linear mixed model. Because not every participant contributed every measure, and because models were fitted on complete cases, the number of participants and observations differs across models. The effective sample size of each model is reported in the corresponding supplementary table, and the full participant flow is shown in Supplementary Figure 1.

# Results

## Demographic

Demographic and clinical characteristics of the sample are summarized in Table 2. The study included 59 cognitively unimpaired older adults, with 30 participants classified as low Aβ risk and 29 as high Aβ risk based on plasma Aβ42/Aβ40 ratio thresholds (Supplementary Figure 2). Two participants (both in the high Aβ risk group) had a CDR of 0.5 reflecting subjective cognitive concerns, while all remaining participants had a CDR of 0. More details on the demographic characteristics of our cohort are reported in the supplementary results. Details on the number of measurements available for each excitability measure are reported in Supplementary Table 1.

Table 2. Demographic, clinical, and biomarker characteristics of the study sample, stratified by Aβ risk group.

| *label* | Total N | Missing | levels | Low Aβ risk | High Aβ risk | Total | statistic | DF | CI | | P |
| --- | --- | --- | --- | --- | --- | --- | --- | --- | --- | --- | --- |
| *Total N (%)* | | | | 30.0 (50.8) | 29.0 (49.2) | 59 | | | | | |
| *Age (y)* | 59 (100.0) | 0 | Mean (SD) | 69.0 (6.9877) | 71.2414 (5.6103) | 70.1017 (6.3942) | -1.361 | 55.2 | -5.542 | 1.059 | 0.1791 |
| *Sex* | 59 (100.0) | 0 | Female | 21.0 (70.0) | 12.0 (41.4) | 33.0 (55.9) | 3.808 | 1 | | | 0.051 |
| | | | Male | 9.0 (30.0) | 17.0 (58.6) | 26.0 (44.1) | | | | | |
| *Race* | 59 (100.0) | 0 | Asian | 3.0 (10.0) | 3.0 (10.3) | 6.0 (10.2) | 0.316 | 2 | | | 0.8536 |
| | | | Black | 2.0 (6.7) | 1.0 (3.4) | 3.0 (5.1) | | | | | |
| | | | White | 25.0 (83.3) | 25.0 (86.2) | 50.0 (84.7) | | | | | |
| *Ethnicity* | 59 (100.0) | 0 | Not Hispanic or Latino | 30.0 (100.0) | 28.0 (96.6) | 58.0 (98.3) | 0 | 1 | | | 0.9864 |
| | | | Hispanic or Latino | | 1.0 (3.4) | 1.0 (1.7) | | | | | |
| *Handedness* | 59 (100.0) | 0 | Left | 1.0 (3.3) | 4.0 (13.8) | 5.0 (8.5) | 3.256 | 2 | | | 0.1964 |
| | | | Right | 29.0 (96.7) | 24.0 (82.8) | 53.0 (89.8) | | | | | |
| | | | No Preference | | 1.0 (3.4) | 1.0 (1.7) | | | | | |
| *Education* | 57 (96.6) | 2 | High School/GED | 2.0 (7.1) | 3.0 (10.3) | 5.0 (8.8) | 4.362 | 4 | | | 0.3593 |
| | | | Associate's Degree | 2.0 (7.1) | 7.0 (24.1) | 9.0 (15.8) | | | | | |
| | | | Bachelor's Degree | 6.0 (21.4) | 3.0 (10.3) | 9.0 (15.8) | | | | | |
| | | | Master's Degree | 12.0 (42.9) | 12.0 (41.4) | 24.0 (42.1) | | | | | |
| | | | Doctorate | 6.0 (21.4) | 4.0 (13.8) | 10.0 (17.5) | | | | | |
| *BMI* | 59 (100.0) | 0 | Mean (SD) | 27.6286 (5.9971) | 27.5871 (5.5723) | 27.6082 (5.7422) | 0.027 | 56.9 | -2.975 | 3.058 | 0.9782 |
| *Height (cm)* | 59 (100.0) | 0 | Mean (SD) | 169.0300 (10.6268) | 168.5797 (9.1997) | 168.8086 (9.8678) | 0.174 | 56.3 | -4.729 | 5.63 | 0.8627 |
| *Weight (kg)* | 59 (100.0) | 0 | Mean (SD) | 79.1050 (18.9490) | 78.7621 (18.6032) | 78.9364 (18.6181) | 0.07 | 57 | -9.447 | 10.133 | 0.9443 |
| *Resting Heart Rate* | 59 (100.0) | 0 | Mean (SD) | 67.1333 (11.8779) | 64.0345 (10.1857) | 65.6102 (11.0937) | 1.077 | 56.2 | -2.665 | 8.863 | 0.2873 |
| *HbA1c* | 59 (100.0) | 0 | Mean (SD) | 5.3333 (0.2987) | 5.5034 (0.3941) | 5.4169 (0.3563) | -1.864 | 52.2 | -0.353 | 0.013 | 0.0663 |
| *HOMA-IR* | 59 (100.0) | 0 | Mean (SD) | 1.4991 (1.0941) | 2.3091 (2.0537) | 1.8972 (1.6737) | -1.882 | 42.4 | -1.679 | 0.059 | 0.0625 |
| *APOE* | 59 (100.0) | 0 | ε2/ε3-ε4 | 8.0 (26.7) | 2.0 (6.9) | 10.0 (16.9) | 11.371 | 2 | | | 0.0034 |
| | | | ε3/ε3 | 21.0 (70.0) | 17.0 (58.6) | 38.0 (64.4) | | | | | |
| | | | ε3/ε4 | 1.0 (3.3) | 10.0 (34.5) | 11.0 (18.6) | | | | | |
| *Aβ42/Aβ40* | 59 (100.0) | 0 | Mean (SD) | 0.1095 (0.0073) | 0.0895 (0.0067) | 0.0997 (0.0123) | 10.947 | 56.8 | 0.016 | 0.024 | <0.0001 |
| *%-tau181* | 49 (83.1) | 10 | Mean (SD) | 13.3688 (3.7737) | 18.1939 (5.8483) | 15.6337 (5.3863) | -3.383 | 36.8 | -7.716 | -1.934 | 0.0017 |
| *%-tau217* | 56 (94.9) | 3 | Mean (SD) | 1.2036 (1.1831) | 3.0275 (2.3875) | 2.1155 (2.0814) | -3.622 | 39.5 | -2.842 | -0.806 | 0.0008 |
| *MMSE* | 59 (100.0) | 0 | Mean (SD) | 29.1333 (0.7761) | 28.6897 (1.1053) | 28.9153 (0.9700) | 1.779 | 50.1 | -0.057 | 0.945 | 0.0813 |
| *PACC5* | 59 (100.0) | 0 | Mean (SD) | 0.2135 (0.5386) | -0.0632 (0.6760) | 0.0775 (0.6206) | 1.735 | 53.5 | -0.043 | 0.596 | 0.0885 |
| *CDR* | 56 (94.9) | 3 | 0 | 28.0 (93.3) | 26.0 (89.7) | 54.0 (91.5) | -1.441 | 27 | -0.087 | 0.015 | 0.4715 |
| | | | 0.5 | 0.0 (0.0) | 2.0 (6.9) | 2.0 (3.4) | | | | | |
| | | | (Missing) | 2.0 (6.7) | 1.0 (3.4) | 3.0 (5.1) | | | | | |
| *GDS* | 59 (100.0) | 0 | Mean (SD) | 1.1000 (1.5166) | 0.6552 (1.0446) | 0.8814 (1.3142) | 1.316 | 51.6 | -0.234 | 1.123 | 0.1941 |

Participants were classified as low or high Aβ risk based on a plasma Aβ42/Aβ40 ratio threshold of 0.10. Continuous variables are reported as mean (SD) and compared between groups using Welch's two-sample t-tests, with 95% confidence intervals for the mean difference. Categorical variables are reported as n (%) and compared using Pearson's chi-square tests. Missing observations were included as a separate category and are indicated in the Missing N column. Abbreviations: APOE, apolipoprotein E genotype; Aβ, amyloid-β; Aβ40, amyloid-β 40; Aβ42, amyloid-β 42; BMI, body mass index; CDR, Clinical Dementia Rating; CI, confidence interval; DF, degrees of freedom; GDS, Geriatric Depression Scale; GED, General Educational Development; HbA1c, glycated hemoglobin; HOMA-IR, homeostatic model assessment of insulin resistance; MMSE, Mini-Mental State Examination; N and n, number of participants; npTau, non-phosphorylated tau; PACC5, Preclinical Alzheimer Cognitive Composite; pTau, phosphorylated tau; SD, standard deviation; y, years; %-tau181, ratio of phosphorylated to non-phosphorylated tau at threonine 181; %-tau217, ratio of phosphorylated to non-phosphorylated tau at threonine 217.

## Primary Aim: Assess the Impact of Aβ42/Aβ40 levels on Corticospinal Excitability

**The association between Aβ risk and rMT depends on waveform.** The linear mixed model revealed a significant interaction between *Aβ risk* and *waveform* on rMT ($p = 0.020$), indicating that the association with Aβ risk differed across the three TMS waveforms. CCD showed a significant main effect ($p = 0.001$). Post hoc comparisons showed lower rMT in the high Aβ risk group for all three waveforms. The difference was largest for monophasic PA stimulation (6.7% MSO, 95% CI 0.2 to 13.2; Cohen’s $d = 0.50$) and smaller for biphasic AP-PA (3.4% MSO, 95% CI −3.0 to 9.8; $d = 0.28$) and biphasic PA-AP stimulation (3.6% MSO, 95% CI −2.8 to 10.0; $d = 0.29$) (see Figure 2A and Supplementary Table 2 for details).

**Recruitment slope is higher in high Aβ risk group.** High Aβ risk was also associated with steeper corticospinal recruitment slopes. The linear model revealed a significant main effect of *Aβ risk* ($p = 0.041$, $R^2 = 0.11$; Cohen’s $d = 0.70$, 95% CI 0.03 to 1.36), indicating steeper corticospinal recruitment in individuals at high risk for brain amyloid accumulation (Figure 2B and Supplementary Table 3 for details).

**ppTMS measures and I/O curve.** Aβ risk was not associated with SICI, LICI or ICF. One I/O curve model showed a significant term at the model level, the rMT-normalized binned curve (Aβ risk × stimulation intensity bin, $p = 0.040$). The largest group difference was in the 1.2 to 1.35 %MSO/rMT bin, with larger MEPs in the low Aβ risk group (0.20 log10 units, 95% CI 0.04 to 0.35; $d = 0.39$). See Supplementary Results and Supplementary Tables 4-10 for details. Of notice, we found an unexpectedly negative main effect of metabolic health indicators HOMA-IR and BMI when predicting ICF (Supplementary Table 6), I/O curve Inflection Point (Supplementary Table 7) and I/O curve maximum slope (Supplementary Table 8).

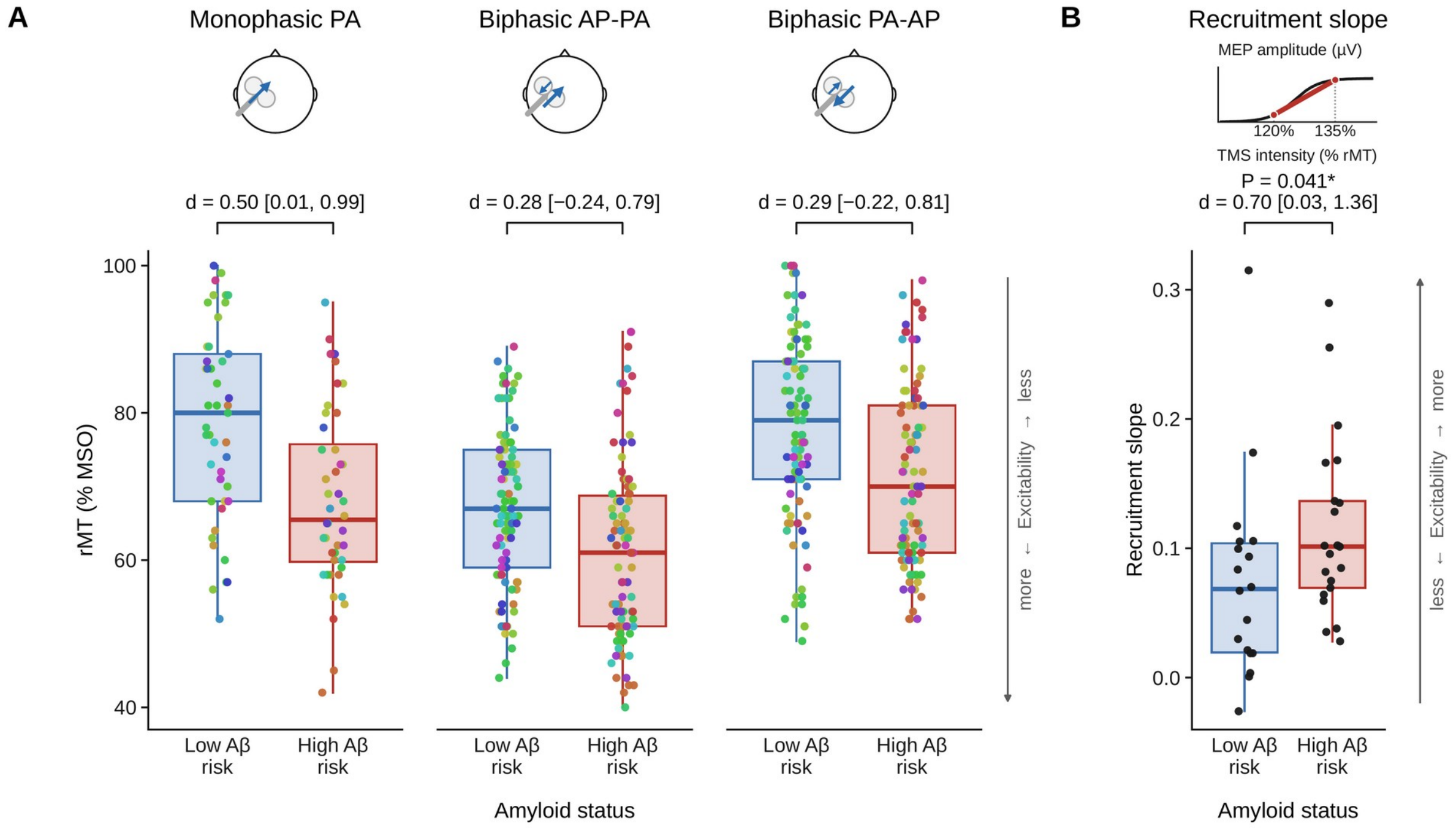

Figure 2: Resting motor threshold and recruitment slope by amyloid-β (Aβ) risk group. (A) Resting motor thresholds (rMTs) obtained with monophasic posterior-anterior (PA), biphasic anterior-posterior to posterior-anterior (AP-PA) and biphasic posterior-anterior to anterior-posterior (PA-AP) stimulation; the Y axis represents rMT in percentage of maximum stimulator output (% MSO). Colored dots represent raw excitability data points, with the same color representing the same participant. (B) Corticospinal recruitment slope; the Y axis represents slope values and black dots represent raw data points (one per participant). For both panels, the X axis represents low and high risk of brain Aβ. Box-plots represent the median (horizontal bar) and the first and third quartiles (box), with whiskers representing 1.5 times the interquartile range. In panel A, Cohen's d with its 95% confidence interval (CI, in brackets) is reported above each waveform for the comparison of Aβ risk groups. In panel B, the p value and Cohen's d with its 95% CI are reported for the effect of Aβ risk. Analyses included $n = 59$ cognitively unimpaired participants ($n = 30$ low Aβ risk, $n = 29$ high Aβ risk); n refers to unique participants, and measure-specific sample sizes are reported in Supplementary Table 1. The resting motor threshold model (panel A) included $n = 58$ participants; data were available for monophasic PA in $n = 54$, biphasic AP-PA in $n = 59$ and biphasic PA-AP in $n = 59$ participants. The recruitment slope model (panel B) included $n = 39$ participants. Abbreviations: Aβ, amyloid-β; AP-PA, anterior-posterior to posterior-anterior; CI, confidence interval; d, Cohen's d; MSO, maximum stimulator output; n, number of participants; P, p value; PA, posterior-anterior; PA-AP, posterior-anterior to anterior-posterior; rMT, resting motor threshold.

## Exploratory Aim: Assess the Impact of %p-Tau181 and %p-Tau217 levels on Corticospinal Excitability

**%pTau181 is associated with rMT and I/O curve parameters**. Among the tau markers, %p-Tau181 showed the largest number of associations with corticospinal excitability. Higher %p-Tau181 was associated with lower rMT (higher excitability) ($p = 0.027$, FDR-corrected $p = 0.107$, $pR^2 = 0.092$, $\beta_{std} = -3.60$), regardless of Aβ risk (Figure 3, Supplementary Table 2). Additionally, %p-Tau181 was significantly associated with a larger upper asymptote of the rMT-corrected I/O curve ($p = 0.004$, FDR-corrected $p = 0.048$, pR2 = 0.20, βstd = 980.8, Figure 4D), indicating that higher %p-Tau181 relates to stronger above-threshold MEP responses independently of individual differences in motor threshold. The association with the upper asymptote of the raw I/O curve did not reach significance ($p = 0.058$, FDR-corrected $p = 0.173$, Figure 4C; Supplementary Table 9). Furthermore, %p-Tau181 was associated with the rMT-corrected I/O curve Inflection Point ($p = 0.012$, FDR-corrected $p = 0.069$, $pR^2 = 0.16$, $\beta_{std} = 0.013$, Figure 4F), indicating that higher %p-Tau181 relates to higher stimulation intensity needed to reach half of the MEP saturation amplitude. The same relationship was not observed with raw stimulation intensities (Figure 4E, Supplementary Table 7).

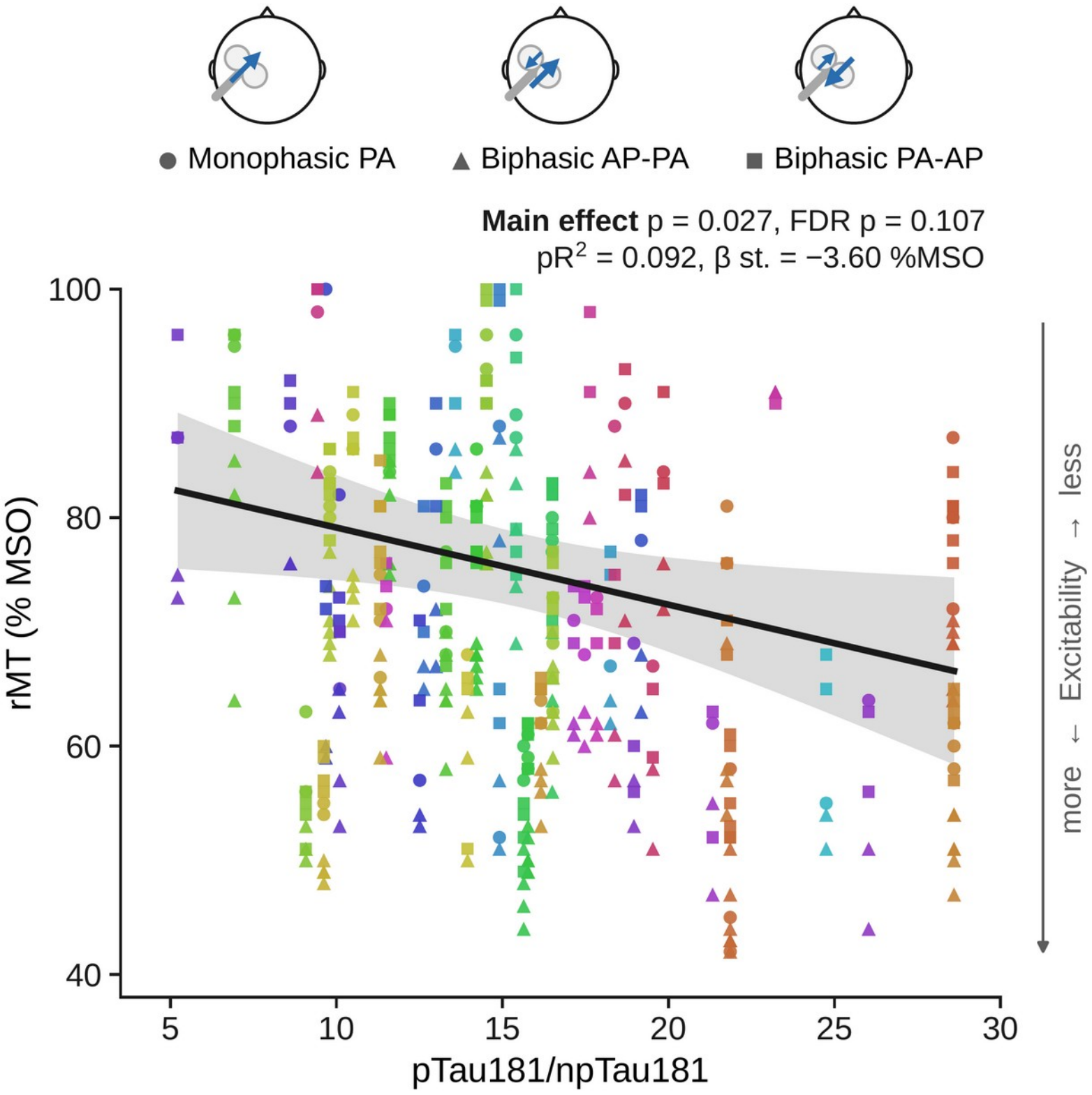

Figure 3: Relationship between resting motor threshold and plasma %p-tau181. rMTs were obtained with monophasic posterior-anterior (PA), biphasic anterior-posterior to posterior-anterior (AP-PA) and biphasic posterior-anterior to anterior-posterior (PA-AP) stimulation. The shape of each point indicates the waveform (circle, monophasic PA; triangle, biphasic AP-PA; square, biphasic PA-AP), as shown by the symbols above the plot, and each color indicates one participant. %p-tau181 is the ratio of phosphorylated to non-phosphorylated tau at threonine 181. The X axis represents %p-tau181 levels; the Y axis represents rMT in percentage of maximum stimulator output (% MSO). Analyses included n = 59 cognitively unimpaired participants (n = 30

low amyloid-β [Aβ] risk, n = 29 high Aβ risk); n refers to unique participants, and measure-specific sample sizes are reported in Supplementary Table 1. The rMT and %p-tau181 model included n = 49 participants. The p value is reported uncorrected and corrected for multiple comparisons with the false discovery rate procedure within %p-tau181 (FDR p). Abbreviations: Aβ, amyloid-β; AP-PA, anterior-posterior to posterior-anterior; FDR, false discovery rate; MSO, maximum stimulator output; n, number of participants; P, p value; PA, posterior-anterior; PA-AP, posterior-anterior to anterior-posterior; $pR^2$, partial $R^2$; rMT, resting motor threshold; β st., standardized beta estimate; %p-tau181, ratio of phosphorylated to non-phosphorylated tau at threonine 181.

**%p-Tau217 is associated with rMT-corrected I/O curve inflection point and ICF.** When the I/O curve was normalized to rMT, %p-Tau217 was associated with I/O Curve Inflection Point ($p = 0.024$, FDR-corrected $p = 0.162$, $pR^2 = 0.12$, $\beta_{std} = 0.026$ Figure 4H) indicating that higher %p-Tau217 also relates to higher stimulation intensity needed to reach half of the MEP saturation amplitude. The same relationship was not observed with raw stimulation intensities (Figure 4G, Supplementary Table 7). In addition, the relationship between %p-Tau217 and ICF varied by Aβ risk status, as indicated by an interaction ($p = 0.043$, FDR-corrected $p = 0.162$, $pR^2 = 0.07$), with a negative association in the high Aβ risk group (slope −0.047, 95% CI −0.082 to −0.013) and no clear association in the low Aβ risk group (0.051, 95% CI −0.035 to 0.136; Figure 5; Supplementary Table 6).

Other models show non-significant effects (Supplementary Tables 2-10). See Supplementary Results for details.

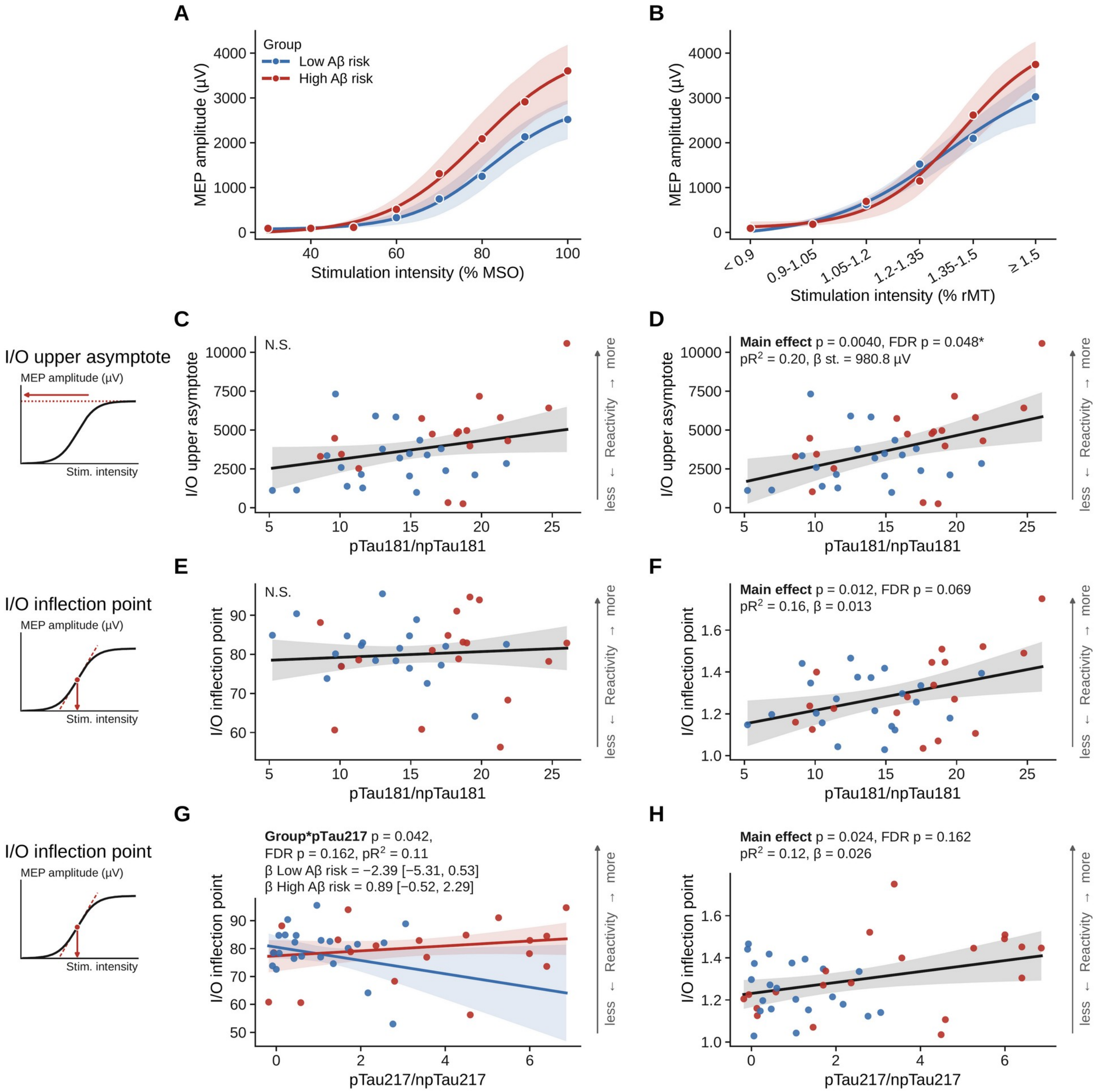

Figure 4: Input-output (I/O) curve characteristics and their associations with plasma tau biomarkers. (A) Average raw I/O curve, with motor evoked potential (MEP) amplitude (µV) by stimulation intensity (% of maximum stimulator output, MSO). (B) Average I/O curve with stimulation intensity normalised to each participant's resting motor threshold (% rMT), binned in 15% increments. In A and B, dots represent group mean amplitudes and shaded areas represent 95% bootstrap confidence intervals around the fitted Boltzmann curves, color-coded by amyloid-β (Aβ) risk status. (C to H) Relationship of plasma %p-tau181 with the raw (C) and rMT-corrected (D) I/O curve upper asymptote (µV) and with the raw (E) and rMT-corrected (F) inflection point, and of plasma %p-tau217 with the raw (G) and rMT-corrected (H) inflection point. In panel G, separate regression lines (shaded areas, 95% confidence intervals) are shown for the low (blue) and high (red) Aβ risk groups because their interaction with %p-tau217 had $p < 0.05$ before correction for multiple comparisons. Slopes within each group are reported as standardized beta estimates with 95% confidence intervals in brackets. For panels C to H, each dot represents one participant, color-coded by Aβ risk status. P values (uncorrected and corrected with the false discovery rate procedure within each tau marker, FDR p) and effect sizes (partial $R^2$ and standardized beta estimate) are reported for associations with uncorrected $p < 0.05$; an asterisk marks FDR $p < 0.05$. Measure-specific sample sizes are reported in Supplementary Table 1. Participants in each model: (A) 43; (B) 47; (C) 38; (D) 39; (E) 37; (F) 39; (G) 41; (H) 42. Abbreviations: Group*pTau217, interaction between Aβ risk group and %p-tau217; N.S., not significant; $pR^2$, partial $R^2$; β and β st., standardized beta estimate; %p-tau181 and %p-tau217, ratios of phosphorylated to non-phosphorylated tau at threonine 181 and 217.

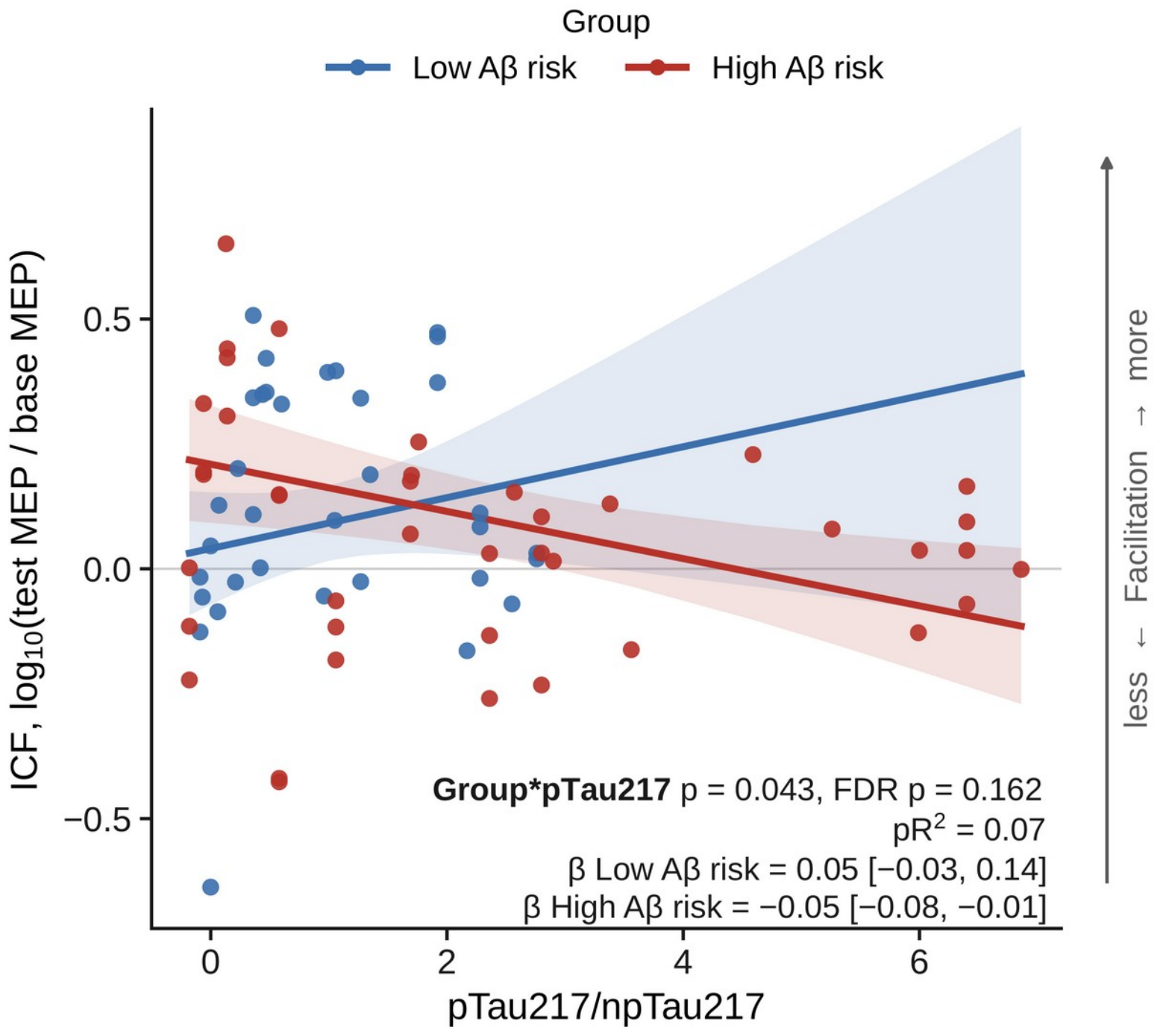

Figure 5: Relationship between intracortical facilitation (ICF) and plasma %p-tau217. The X axis represents %p-tau217; the Y axis represents ICF, the ratio between the conditioned (test) motor evoked potential (MEP) and the unconditioned (baseline) MEP on a log10 scale: 0 indicates equal amplitude, positive values indicate a larger conditioned MEP, and negative values the opposite. Analyses included n = 59 cognitively unimpaired participants (n = 30 low amyloid-β [Aβ] risk, n = 29 high Aβ risk); n refers to unique participants, and measure-specific sample sizes are reported in Supplementary Table 1. The ICF and %p-tau217 model included n = 46 participants. The p value of the interaction between Aβ risk group and %p-tau217 is reported uncorrected and corrected with the false discovery rate procedure within %p-tau217 (FDR p); the slopes within each Aβ risk group are reported as standardized beta estimates with 95% confidence intervals in brackets. Abbreviations: Aβ, amyloid-β; FDR, false discovery rate; Group*pTau217, interaction between Aβ risk group and %p-tau217; ICF, intracortical facilitation; MEP, motor evoked potential; n, number of participants; P, p value; $pR^2$, partial $R^2$; β, standardized beta estimate; %p-tau217, ratio of phosphorylated to non-phosphorylated tau at threonine 217.

# Discussion

Symptomatic AD has long been associated with altered TMS measures of motor cortex excitability. This study provides evidence that several of these changes are present in cognitively unimpaired older adults at elevated risk of brain amyloid. High Aβ risk individuals showed a steeper corticospinal recruitment slope and a waveform-dependent difference in rMT, most evident as lower monophasic PA rMT, consistent with hyperexcitability. In exploratory analyses, plasma %p-Tau181 was associated with multiple measures (rMT, I/O curve inflection point, and upper asymptote) independently of Aβ risk, and plasma %p-Tau217, to a lesser extent, with the I/O curve inflection point and an Aβ risk-dependent association with ICF. These findings suggest that early amyloid accumulation, even below clinical thresholds, may contribute to cortical hyperexcitability, and they extend the motor cortex changes reported in symptomatic AD to older adults at high amyloid risk.

The group difference was largest for monophasic PA, which preferentially activates the interneurons generating I1-waves [59,60], the earliest cortical output at threshold [61], whereas biphasic pulses engage multiple populations less selectively [59,62]. The lower PA rMT may therefore reflect a change in the excitability of the circuits that generate early I-waves. One possible molecular explanation is that Aβ oligomers upregulate Nav1.6 and increase persistent sodium currents, enhancing subthreshold excitability [17,63]. The PA effect may also relate to layer II/III pyramidal neurons being early sites of cortical Aβ accumulation [64]. The parallel %p-Tau181 association is consistent with these same threshold-level circuits being affected by the broader, amyloid-driven phosphorylation cascade that %p-Tau181 indexes, rather than by regional tangle burden, which does not yet involve motor cortex at this stage.

Several factors other than cortical excitability influence rMT. The most important anatomical factor is the distance between the scalp and the cortex, with approximately 3% more stimulator output required for each additional millimeter [65]. Coil-to-cortex distance did not differ between Aβ risk groups ($p = 0.275$ and $p = 0.561$ for the monophasic and biphasic sessions) and was included as a covariate in all rMT models. Race was similarly distributed in the two groups, but most participants were White, so its influence could not be tested. Sleep duration, which may also influence rMT, was not recorded. Day-to-day variability was small. Nonetheless, rMT measured on separate days showed good to excellent between-session reliability (intraclass correlation 0.86 to 0.92), did not change systematically across visits and was not more variable in the high Aβ risk group (Supplementary Table 11 and Supplementary Figure 3), in line with previous reports in older adults [66].

We also found a steeper corticospinal recruitment slope in the high Aβ risk group, indicating faster motor neuron recruitment with increasing intensity [67,68], and the I/O curve upper asymptote showed the same direction. Together these may reflect enhanced excitatory transmission, consistent with evidence that Aβ oligomers enhance glutamatergic signaling through reduced astrocytic glutamate uptake [6,69] and an NMDA/AMPA balance favoring AMPA-mediated excitation [6], and that neurons near Aβ plaques show elevated calcium and enhanced synaptic responses [6,7]. These associations could also reflect network-level effects of distant amyloid.

In exploratory analyses, plasma tau related to three components of corticospinal excitability: threshold excitability (rMT), maximal corticospinal output (I/O curve upper asymptote) and the position of the suprathreshold recruitment curve (I/O curve inflection point). Higher %p-Tau181 was associated with a larger upper asymptote of the rMT-normalized I/O curve, paralleling the direction of the Aβ risk effect, whereas both %p-Tau181 and %p-Tau217 were associated with a rightward shift of the rMT-corrected inflection point, indicating that a higher intensity was needed to reach half the maximal response, i.e., reduced suprathreshold excitability. This shift emerged only after normalizing intensities to individual rMT. Because the normalized inflection point is expressed relative to each participant’s rMT, the %p-Tau181 association may partly reflect its association with lower rMT. This would not apply to %p-Tau217, which was not associated with rMT. The rightward shift mirrors the tau-related ICF reduction (discussed below) and may help reconcile the threshold-versus-suprathreshold directions: at threshold, %p-Tau181 related to lower rMT (hyperexcitability), whereas at suprathreshold intensities both markers related to a rightward inflection shift and reduced ICF (reduced excitability).

One possible explanation is that threshold and suprathreshold measures weight different cellular substrates. rMT is sensitive to voltage-gated sodium channel function, which Aβ is well positioned to modulate. Suprathreshold MEP amplitude and the position of the I/O curve inflection point, in contrast, depend more heavily on glutamatergic transmission, and particularly on AMPA receptor availability and function at corticospinal synapses. Phosphorylated tau has been shown to drive calcineurin-dependent internalization of AMPA receptors, mislocalize to dendritic spines, and disrupt AMPA-R trafficking machinery [70,71]. Within this framework, the presymptomatic-stage excitability profile we observe is compatible with a scenario in which Aβ-driven sodium-channel modulation dominates threshold-level circuits while tau-driven AMPA-R dysfunction begins to manifest at the suprathreshold and facilitation levels, producing opposing directional effects on the two classes of measure. This interpretation reflects a relative rather than absolute pharmacological dissociation [31,32], and the cross-sectional design cannot test the cellular substrate in vivo; nonetheless, the convergence of tau-related signals on suprathreshold measures [70,72,73], contrasted with threshold-level hyperexcitability where Aβ–sodium-channel mechanisms are best documented [5], offers a testable framework for future pharmacological-TMS and imaging studies.

With the paired-pulse protocols used, we detected no main effect of Aβ risk on SICI or LICI, in contrast with symptomatic AD, where both are typically reduced [29,34,74]. GABAergic dysfunction may emerge later: in APP-transgenic mice, GABAergic interneurons increase activity during the earliest amyloid stages and become dysfunctional only later [72]. Regional factors may contribute: hippocampal parvalbumin interneurons show early vulnerability [9,75] while motor cortical circuits may be more resilient, and cholinergic degeneration driving later GABAergic dysfunction [27] may not yet have progressed. At threshold, monophasic PA evokes I1 waves from excitatory interneurons, whereas SICI primarily affects late I-waves mediated by GABAergic circuits [61,76]. Lower PA rMT without a detectable SICI difference is consistent with Aβ-related effects preferentially involving excitatory threshold-level circuits, possibly reflecting a hierarchical vulnerability with excitatory circuits affected first.

ICF showed no main effect of Aβ risk, consistent with its preservation in symptomatic AD [26,29]. However, we observed a %p-Tau217 × Aβ risk interaction, with a negative association between %p-Tau217 and ICF in the high Aβ risk group only. This warrants caution as ICF pharmacology is only partially understood, attributed to NMDA-mediated facilitation with a GABA-A contribution but variably sensitive to pharmacological manipulation [31,32], so mechanistic conclusions remain tentative.

Higher tau phosphorylation relating to lower facilitation at first seems at odds with the hyperexcitability hypothesis. However, animal models indicate opposing effects, with soluble Aβ driving hyperactivity [6,7] and pathological tau suppressing neuronal activity, the latter dominating when both are present [72,73]. Our finding could reflect early tau-related circuit suppression against an Aβ-driven hyperexcitable background, consistent with the reduced suprathreshold excitability described above. Although tau deposition in motor cortex is a late Braak event [77,78], plasma %p-Tau217 reflects brain-wide phosphorylation preceding tangle formation rather than regional tangle burden [49,79], so the association may reflect soluble hyperphosphorylated tau acting locally or network-level effects from upstream regions. As the first report of such an interaction in cognitively unimpaired adults, it requires replication with regional tau measures.

BMI and HOMA-IR emerged as significant predictors in several models, most notably higher insulin resistance with reduced ICF, and BMI with the raw I/O curve inflection point and with rMT in the %p-Tau181 model. These metabolic associations are discussed in the Supplementary Discussion.

In this study, we investigated the motor cortex as its excitability can be measured directly through motor evoked potentials. The differences we observed may reflect a broader change in cortical excitability rather than a process specific to the motor system. In addition, unlike PET imaging of plaques and tangles, plasma biomarkers reflect dynamic circulating levels of amyloid and tau. The associations we observed might therefore capture a systemic effect of emerging AD-related molecular changes rather than a local effect of pathology in the motor cortex. Subtle motor changes, such as gait slowing, have been reported years before the diagnosis of mild cognitive impairment [80]. Motor function was not assessed in this cohort, and its relationship with corticospinal excitability is a direction for future studies. If these excitability differences contribute to disease progression, they may also be a target for interventions that aim to restore normal excitability. Examples include levetiracetam, which reduced hippocampal hyperactivity and improved memory performance in amnestic mild cognitive impairment [12], and noninvasive brain stimulation, which has shown preliminary evidence of slowing clinical decline in AD [81]. In this context, TMS measures might help identify individuals who could benefit and verify that an intervention engages its target.

# Limitations and Future Directions

This is a cross-sectional study and thus cannot determine temporal ordering or causal direction. Thus, future longitudinal studies (ideally, spanning normal ageing through preclinical and clinical AD), are needed to define the sensitivity and specificity of TMS metrics for preclinical AD. In addition, the tau analyses were exploratory and not powered a priori. The associations may also depend in part on the covariates retained by backward elimination. Our findings should be confirmed in larger, independent samples.

Three features of our biomarker approach bound the interpretation of these results. First, the plasma Aβ42/Aβ40 threshold was prespecified and matched to the assay and population of a validated reference cohort, but no consensus cutoff exists across assays, so the boundary between groups remains methodological rather than biological. Second, the test-retest reliability of plasma AD biomarkers is still being characterized, so single-timepoint sampling carries within-person variability of unknown magnitude. Third, in the absence of amyloid and tau PET, these biomarkers index soluble and phosphorylated species rather than fibrillar deposits, leaving the relationship with insoluble amyloid and tangle burden to be established directly. Each of these sources of variability, together with peripheral influences on Aβ metabolism, would blur rather than sharpen the group distinction, so our associations are more plausibly underestimated than overestimated.

Our TMS protocol also reflects methodological choices to be tested in future work. Monophasic PA thresholds were acquired without the EEG cap and biphasic thresholds with it; although this may affect comparability, all analyses were corrected for coil-to-cortex distance. The paired-pulse protocol used single, literature-based interstimulus intervals; individualizing these or mapping full inhibitory and facilitatory profiles could increase sensitivity to subtle preclinical changes.

Finally, preclinical AD is biologically and demographically heterogeneous. We addressed this in part by stratifying on plasma amyloid risk and adjusting for age, sex, APOE ε4, and metabolic indices; nonetheless, our single-site cohort had limited demographic and clinical diversity, and generalizability across the broader at-risk population remains to be established.

# Conclusions

In older adults without clinically detectable cognitive impairment, greater Alzheimer’s disease-related plasma biomarker burden was associated with measurable differences in motor cortical physiology. These differences were most evident in threshold-level corticospinal excitability and did not affect all TMS measures in the same direction. Elevated Aβ risk was associated with a steeper recruitment slope and waveform-dependent differences in rMT, which may reflect amyloid-related modulation of voltage-gated sodium channel and glutamatergic function, whereas, in exploratory analyses, plasma tau phosphorylation related to a partly overlapping set of suprathreshold measures. Establishing the temporal ordering of these changes will require longitudinal cohorts combined with amyloid and tau PET. Cognitively unimpaired older adults differed in cortical physiology by biomarker status, so studies relating AD pathology to neurophysiology may need to account for biomarker-defined amyloid risk as a distinct category: cognitively unimpaired but neurophysiologically impaired.

# List of abbreviations

AD, Alzheimer's disease; AMPA, α-amino-3-hydroxy-5-methyl-4-isoxazolepropionic acid; AP-PA, anterior-posterior to posterior-anterior; APB, abductor pollicis brevis; APOE, apolipoprotein E; Aβ, amyloid-β; BMI, body mass index; CCD, coil-to-cortex distance; CDR, Clinical Dementia Rating; CI, confidence interval; CS, conditioning stimulus; EEG, electroencephalography; FDI, first dorsal interosseous; FDR, false discovery rate; GABA, γ-aminobutyric acid; HbA1c, glycated hemoglobin; HOMA-IR, homeostatic model assessment of insulin resistance; ICF, intracortical facilitation; I/O, input/output; ISI, interstimulus interval; LICI, long-interval intracortical inhibition; MEP, motor evoked potential; MMSE, Mini-Mental State Examination; MRI, magnetic resonance imaging; MSO, maximum stimulator output; NMDA, N-methyl-D-aspartate; PA, posterior-anterior; PA-AP, posterior-anterior to anterior-posterior; PACC5, Preclinical Alzheimer Cognitive Composite; PET, positron emission tomography; p-tau, phosphorylated tau; rMT, resting motor threshold; SD, standard deviation; SI, stimulation intensity; SICI, short-interval intracortical inhibition; TMS, transcranial magnetic stimulation; TS, test stimulus.

# Declarations

## Ethics approval and consent to participate

All procedures were approved by the Institutional Review Board of Beth Israel Deaconess Medical Center, Boston, MA, USA (protocols 2020P-000889 and 2020P-001152), and were conducted in accordance with the 1964 Declaration of Helsinki and its later amendments. All participants provided written informed consent prior to participation.

## Consent for publication

Not applicable.

## Availability of data and materials

The data that support the findings of this study are available from the corresponding authors upon reasonable request.

## Competing interests

The authors declare no competing interests.

## Funding

This work was supported by the BrightFocus Foundation (A20201288S) and the National Institutes of Health (NIH; R01AG070077). Recruitment support was provided by the BU ADRC, which was funded by the NIH (P30AG072978, U01NS086659, and U54NS115266).

## Authors' contributions

PJF conceived the original project, acquired the funding, and supervised the project. GB, EF, and PJF acquired the data. PJF and GB designed the analysis with input from BP, JHC, RO, MMS, and SSB. GB performed the formal analysis, developed the analysis software, interpreted the data and produced the figures. GB wrote the original draft. BP, JHC, EF, RO, MMS, SSB and PJF critically revised the manuscript. All authors read and approved the final manuscript.

### Acknowledgements

The authors thank the study participants and staff that made this study possible. Plasma Alzheimer’s disease biomarker assays were performed by C2N Diagnostics (St. Louis, MO, USA); the authors acknowledge the assistance and contribution of C2N Diagnostics, including its Services and its ownership rights in any C2N intellectual property.

### Use of artificial intelligence tools

A large language model (LLM, Claude, Anthropic) was used to assist with writing and checking the analysis code and with editing parts of the text. All outputs from LLMs were reviewed and verified by the authors, who take full responsibility for the content of this article.

# References

1. Shankar GM, Walsh DM. Alzheimer’s disease: synaptic dysfunction and Aβ. Mol Neurodegener. 2009;4:48. https://doi.org/10.1186/1750-1326-4-48

2. Busche MA, Konnerth A. Impairments of neural circuit function in Alzheimer’s disease. Philos Trans R Soc Lond B Biol Sci. 2016;371:20150429. https://doi.org/10.1098/rstb.2015.0429

3. Palop JJ, Mucke L. Amyloid-β–induced neuronal dysfunction in Alzheimer’s disease: from synapses toward neural networks. Nat Neurosci. 2010;13:812–8. https://doi.org/10.1038/nn.2583

4. Vossel KA, Tartaglia MC, Nygaard HB, Zeman AZ, Miller BL. Epileptic activity in Alzheimer’s disease: causes and clinical relevance. Lancet Neurol. 2017;16:311–22. https://doi.org/10.1016/S1474-4422(17)30044-3

5. D’Amelio M, Rossini PM. Brain excitability and connectivity of neuronal assemblies in Alzheimer’s disease: From animal models to human findings. Prog Neurobiol. 2012;99:42–60. https://doi.org/10.1016/j.pneurobio.2012.07.001

6. Zott B, Simon MM, Hong W, Unger F, Chen-Engerer H-J, Frosch MP, et al. A vicious cycle of β amyloid-dependent neuronal hyperactivation. Science. 2019;365:559–65. https://doi.org/10.1126/science.aay0198

7. Busche MA, Eichhoff G, Adelsberger H, Abramowski D, Wiederhold K-H, Haass C, et al. Clusters of Hyperactive Neurons Near Amyloid Plaques in a Mouse Model of Alzheimer’s Disease. Science. 2008;321:1686–9. https://doi.org/10.1126/science.1162844

8. Palop JJ, Chin J, Roberson ED, Wang J, Thwin MT, Bien-Ly N, et al. Aberrant excitatory neuronal activity and compensatory remodeling of inhibitory hippocampal circuits in mouse models of Alzheimer’s disease. Neuron. 2007;55:697–711. https://doi.org/10.1016/j.neuron.2007.07.025

9. Verret L, Mann EO, Hang GB, Barth AMI, Cobos I, Ho K, et al. Inhibitory Interneuron Deficit Links Altered Network Activity and Cognitive Dysfunction in Alzheimer Model. Cell. 2012;149:708–21. https://doi.org/10.1016/j.cell.2012.02.046

10. Lam AD, Deck G, Goldman A, Eskandar EN, Noebels J, Cole AJ. Silent hippocampal seizures and spikes identified by foramen ovale electrodes in Alzheimer’s disease. Nat Med. 2017;23:678–80. https://doi.org/10.1038/nm.4330

11. Lam AD, Thibault EG, Mayblyum DV, Hsieh S, Pellerin KR, Sternberg EJ, et al. Association of Seizure Foci and Location of Tau and Amyloid Deposition and Brain Atrophy in Patients With Alzheimer Disease and Seizures. Neurology. 2024;103:e209920. https://doi.org/10.1212/WNL.0000000000209920

12. Bakker A, Krauss GL, Albert MS, Speck CL, Jones LR, Stark CE, et al. Reduction of Hippocampal Hyperactivity Improves Cognition in Amnestic Mild Cognitive Impairment. Neuron. Elsevier; 2012;74:467–74. https://doi.org/10.1016/j.neuron.2012.03.023

13. Sperling RA, LaViolette PS, O’Keefe K, O’Brien J, Rentz DM, Pihlajamaki M, et al. Amyloid Deposition Is Associated with Impaired Default Network Function in Older Persons without Dementia. Neuron. Elsevier; 2009;63:178–88. https://doi.org/10.1016/j.neuron.2009.07.003

14. Sperling RA, Donohue MC, Raman R, Sun C-K, Yaari R, Holdridge K, et al. Association of Factors With Elevated Amyloid Burden in Clinically Normal Older Individuals. JAMA Neurol. 2020;77:735. https://doi.org/10.1001/jamaneurol.2020.0387

15. Grothe MJ, Barthel H, Sepulcre J, Dyrba M, Sabri O, Teipel SJ, et al. In vivo staging of regional amyloid deposition. Neurology. 2017;89:2031–8. https://doi.org/10.1212/WNL.0000000000004643

16. Suvà D, Favre I, Kraftsik R, Esteban M, Lobrinus A, Miklossy J. Primary motor cortex involvement in Alzheimer disease. J Neuropathol Exp Neurol. 1999;58:1125–34. https://doi.org/10.1097/00005072-199911000-00002

17. Wang Z, Jackson RJ, Hong W, Taylor WM, Corbett GT, Moreno A, et al. Human Brain-Derived Aβ Oligomers Bind to Synapses and Disrupt Synaptic Activity in a Manner That Requires APP. J Neurosci Off J Soc Neurosci. 2017;37:11947–66. https://doi.org/10.1523/JNEUROSCI.2009-17.2017

18. Bertazzoli G, Canu E, Bagattini C, Freri F, Bonfiglio NS, Brignani D, et al. Network-Targeted TMS-EEG Markers in Mild Cognitive Impairment and Alzheimer’s Disease Dementia. 2025 [cited 2025 Nov 9]; https://doi.org/10.5281/zenodo.17162745

19. Ozdemir RA, Passera B, Fried PJ, Press D, Shaughnessy LW, Buss S, et al. Neurophysiological signatures of default mode network dysfunction and cognitive decline in Alzheimer’s disease. Sci Adv. American Association for the Advancement of Science; 2025;11:eadt8991. https://doi.org/10.1126/sciadv.adt8991

20. Karikari TK, Pascoal TA, Ashton NJ, Janelidze S, Benedet AL, Rodriguez JL, et al. Blood phosphorylated tau 181 as a biomarker for Alzheimer’s disease: a diagnostic performance and prediction modelling study using data from four prospective cohorts. Lancet Neurol. 2020;19:422–33. https://doi.org/10.1016/S1474-4422(20)30071-5

21. Thijssen EH, La Joie R, Wolf A, Strom A, Wang P, Iaccarino L, et al. Diagnostic value of plasma phosphorylated tau181 in Alzheimer’s disease and frontotemporal lobar degeneration. Nat Med. 2020;26:387–97. https://doi.org/10.1038/s41591-020-0762-2

22. Feizpour A, Doré V, Bourgeat P, Doecke JD, Canovas R, Laws SM, et al. Plasma Aβ42/40 predicts progression from Aβ-amyloid negative to positive PET scans. J Prev Alzheimers Dis. 2026;13:100455. https://doi.org/10.1016/j.tjpad.2025.100455

23. Rissman RA, Langford O, Raman R, Donohue MC, Abdel‐Latif S, Meyer MR, et al. Plasma Aβ42/Aβ40 and phospho‐tau217 concentration ratios increase the accuracy of amyloid PET classification in preclinical Alzheimer’s disease. Alzheimers Dement. 2024;20:1214–24. https://doi.org/10.1002/alz.13542

24. Salvadó G, Ossenkoppele R, Ashton NJ, Beach TG, Serrano GE, Reiman EM, et al. Specific associations between plasma biomarkers and postmortem amyloid plaque and tau tangle loads. EMBO Mol Med. 2023;15:e17123. https://doi.org/10.15252/emmm.202217123

25. Therriault J, Vermeiren M, Servaes S, Tissot C, Ashton NJ, Benedet AL, et al. Association of Phosphorylated Tau Biomarkers With Amyloid Positron Emission Tomography vs Tau Positron Emission Tomography. JAMA Neurol. 2023;80:188–99. https://doi.org/10.1001/jamaneurol.2022.4485

26. Di Lazzaro V, Oliviero A, Pilato F, Saturno E, Dileone M, Marra C, et al. Motor cortex hyperexcitability to transcranial magnetic stimulation in Alzheimer’s disease. J Neurol Neurosurg Psychiatry. 2004;75:555–9. https://doi.org/10.1136/jnnp.2003.018127

27. Ferreri F, Pauri F, Pasqualetti P, Fini R, Dal Forno G, Rossini PM. Motor cortex excitability in Alzheimer’s disease: A transcranial magnetic stimulation study. Ann Neurol. 2003;53:102–8. https://doi.org/10.1002/ana.10416

28. Joseph S, Patterson R, Wang W, Blumberger DM, Rajji TK, Kumar S. Quantitative Assessment of Cortical Excitability in Alzheimer’s Dementia and Its Association with Clinical Symptoms: A Systematic Review and Meta-Analyses. J Alzheimers Dis JAD. 2022;88:867–91. https://doi.org/10.3233/JAD-210311

29. Mimura Y, Nishida H, Nakajima S, Tsugawa S, Morita S, Yoshida K, et al. Neurophysiological biomarkers using transcranial magnetic stimulation in Alzheimer’s disease and mild cognitive impairment: A systematic review and meta-analysis. Neurosci Biobehav Rev. 2021;121:47–59. https://doi.org/10.1016/j.neubiorev.2020.12.003

30. Kujirai T, Caramia MD, Rothwell JC, Day BL, Thompson PD, Ferbert A, et al. Corticocortical inhibition in human motor cortex. J Physiol. 1993;471:501–19. https://doi.org/10.1113/jphysiol.1993.sp019912

31. Paulus W, Classen J, Cohen LG, Large CH, Di Lazzaro V, Nitsche M, et al. State of the art: Pharmacologic effects on cortical excitability measures tested by transcranial magnetic stimulation. Brain Stimulat. Elsevier Inc.; 2008;1:151–63. https://doi.org/10.1016/j.brs.2008.06.002

32. Ziemann U, Reis J, Schwenkreis P, Rosanova M, Strafella A, Badawy R, et al. TMS and drugs revisited 2014. Clin Neurophysiol. 2015;126:1847–68. https://doi.org/10.1016/j.clinph.2014.08.028

33. Zadey S, Buss SS, McDonald K, Press DZ, Pascual-Leone A, Fried PJ. Higher motor cortical excitability linked to greater cognitive dysfunction in Alzheimer’s disease: results from two independent cohorts. Neurobiol Aging. 2021;108:24–33. https://doi.org/10.1016/j.neurobiolaging.2021.06.007

34. Benussi A, Di Lorenzo F, Dell’Era V, Cosseddu M, Alberici A, Caratozzolo S, et al. Transcranial magnetic stimulation distinguishes Alzheimer disease from frontotemporal dementia. Neurology. 2017;89:665–72. https://doi.org/10.1212/WNL.0000000000004232

35. Folstein MF, Folstein SE, McHugh PR. “Mini-mental state.” J Psychiatr Res. 1975;12:189–98. https://doi.org/10.1016/0022-3956(75)90026-6

36. Morris JC. The Clinical Dementia Rating (CDR): Current version and scoring rules. Neurology. 1993;43:2412. https://doi.org/10.1212/WNL.43.11.2412-a

37. World Medical Association. World Medical Association Declaration of Helsinki: ethical principles for medical research involving human subjects. JAMA. 2013;310:2191–4. https://doi.org/10.1001/jama.2013.281053

38. Wahlund LO, Barkhof F, Fazekas F, Bronge L, Augustin M, Sjögren M, et al. A New Rating Scale for Age-Related White Matter Changes Applicable to MRI and CT. Stroke. 2001;32:1318–22. https://doi.org/10.1161/01.STR.32.6.1318

39. Rossi S, Hallett M, Rossini PM, Pascual-Leone A, Safety of TMS Consensus Group TS of TC. Safety, ethical considerations, and application guidelines for the use of transcranial magnetic stimulation in clinical practice and research. Clin Neurophysiol Off J Int Fed Clin Neurophysiol. NIH Public Access; 2009;120:2008–39. https://doi.org/10.1016/j.clinph.2009.08.016

40. Rossi S, Antal A, Bestmann S, Bikson M, Brewer C, Brockmöller J, et al. Safety and recommendations for TMS use in healthy subjects and patient populations, with updates on training, ethical and regulatory issues: Expert Guidelines. Clin Neurophysiol Off J Int Fed Clin Neurophysiol. 2021;132:269–306. https://doi.org/10.1016/j.clinph.2020.10.003

41. Eastwood SM, Meyer MR, Kirmess KM, Wente-Roth TL, Irvin F, Holubasch MS, et al. PrecivityAD2™ Blood Test: Analytical Validation of an LC-MS/MS Assay for Quantifying Plasma Phospho-tau217 and Non-Phospho-tau217 Peptide Concentrations That Are Used with Plasma Amyloid-β42/40 in a Multianalyte Assay with Algorithmic Analysis for Detecting Brain Amyloid Pathology. Diagnostics. 2024;14:1739. https://doi.org/10.3390/diagnostics14161739

42. Ovod V, Ramsey KN, Mawuenyega KG, Bollinger JG, Hicks T, Schneider T, et al. Amyloid β concentrations and stable isotope labeling kinetics of human plasma specific to central nervous system amyloidosis. Alzheimers Dement. 2017;13:841–9. https://doi.org/10.1016/j.jalz.2017.06.2266

43. Schindler SE, Bollinger JG, Ovod V, Mawuenyega KG, Li Y, Gordon BA, et al. High-precision plasma β-amyloid 42/40 predicts current and future brain amyloidosis. Neurology [Internet]. 2019 [cited 2025 June 6];93. https://doi.org/10.1212/WNL.0000000000008081

44. Nakamura A, Kaneko N, Villemagne VL, Kato T, Doecke J, Doré V, et al. High performance plasma amyloid-β biomarkers for Alzheimer’s disease. Nature. 2018;554:249–54. https://doi.org/10.1038/nature25456

45. Hu Y, Kirmess KM, Meyer MR, Rabinovici GD, Gatsonis C, Siegel BA, et al. Assessment of a Plasma Amyloid Probability Score to Estimate Amyloid Positron Emission Tomography Findings Among Adults With Cognitive Impairment. JAMA Netw Open. 2022;5:e228392. https://doi.org/10.1001/jamanetworkopen.2022.8392

46. West T, Kirmess KM, Meyer MR, Holubasch MS, Knapik SS, Hu Y, et al. A blood-based diagnostic test incorporating plasma Aβ42/40 ratio, ApoE proteotype, and age accurately identifies brain amyloid status: findings from a multi cohort validity analysis. Mol Neurodegener. 2021;16:30. https://doi.org/10.1186/s13024-021-00451-6

47. Rafii MS, Sperling RA, Donohue MC, Zhou J, Roberts C, Irizarry MC, et al. The AHEAD 3‐45 Study: Design of a prevention trial for Alzheimer’s disease. Alzheimers Dement. 2023;19:1227–33. https://doi.org/10.1002/alz.12748

48. Busche MA, Hyman BT. Synergy between amyloid-β and tau in Alzheimer’s disease. Nat Neurosci. 2020;23:1183–93. https://doi.org/10.1038/s41593-020-0687-6

49. Mattsson‐Carlgren N, Janelidze S, Bateman RJ, Smith R, Stomrud E, Serrano GE, et al. Soluble P‐tau217 reflects amyloid and tau pathology and mediates the association of amyloid with tau. EMBO Mol Med. 2021;13:e14022. https://doi.org/10.15252/emmm.202114022

50. Ashton NJ, Brum WS, Di Molfetta G, Benedet AL, Arslan B, Jonaitis E, et al. Diagnostic Accuracy of a Plasma Phosphorylated Tau 217 Immunoassay for Alzheimer Disease Pathology. JAMA Neurol. 2024;81:255. https://doi.org/10.1001/jamaneurol.2023.5319

51. Palmqvist S, Janelidze S, Quiroz YT, Zetterberg H, Lopera F, Stomrud E, et al. Discriminative Accuracy of Plasma Phospho-tau217 for Alzheimer Disease vs Other Neurodegenerative Disorders. JAMA. 2020;324:772. https://doi.org/10.1001/jama.2020.12134

52. Ilic TV, Korchounov A, Ziemann U. Complex modulation of human motor cortex excitability by the specific serotonin re-uptake inhibitor sertraline. Neurosci Lett. 2002;319:116–20. https://doi.org/10.1016/S0304-3940(01)02563-0

53. Kemlin C, Moulton E, Leder S, Houot M, Meunier S, Rosso C, et al. Redundancy Among Parameters Describing the Input-Output Relation of Motor Evoked Potentials in Healthy Subjects and Stroke Patients. Front Neurol. 2019;10:535. https://doi.org/10.3389/fneur.2019.00535

54. Cho JH, Passera B, Bertazzoli G, Ozdemir RA, Gomaa B, Ferry E, et al. Input-output curves demonstrate motor cortex hyperexcitability associated with cognitive impairment in Alzheimer’s disease. Neurobiol Aging. 2026;168:147–58. https://doi.org/10.1016/j.neurobiolaging.2026.08.002

55. Valls-Solé J, Pascual-Leone A, Wassermann EM, Hallett M. Human motor evoked responses to paired transcranial magnetic stimuli. Electroencephalogr Clin Neurophysiol Potentials Sect. 1992;85:355–64. https://doi.org/10.1016/0168-5597(92)90048-G

56. Wassermann EricM, Samii A, Mercuri B, Ikoma K, Oddo D, Grill StephenE, et al. Responses to paired transcranial magnetic stimuli in resting, active, and recently activated muscles. Exp Brain Res [Internet]. 1996 [cited 2025 June 6];109. https://doi.org/10.1007/BF00228638

57. R Core Team. R: a language and environment for statistical computing [Internet]. Vienna, Austria: R Foundation for Statistical Computing; 2023. https://www.R-project.org/

58. Benjamini Y, Hochberg Y. Controlling the False Discovery Rate: A Practical and Powerful Approach to Multiple Testing. J R Stat Soc Ser B Methodol. 1995;57:289–300.

59. Di Lazzaro V, Oliviero A, Mazzone P, Insola A, Pilato F, Saturno E, et al. Comparison of descending volleys evoked by monophasic and biphasic magnetic stimulation of the motor cortex in conscious humans. Exp Brain Res. 2001;141:121–7. https://doi.org/10.1007/s002210100863

60. Ziemann U. I-waves in motor cortex revisited. Exp Brain Res. 2020;238:1601–10. https://doi.org/10.1007/s00221-020-05764-4

61. Di Lazzaro V, Rothwell JC. Corticospinal activity evoked and modulated by non-invasive stimulation of the intact human motor cortex. J Physiol. 2014;592:4115–28. https://doi.org/10.1113/jphysiol.2014.274316

62. Sommer M, Ciocca M, Chieffo R, Hammond P, Neef A, Paulus W, et al. TMS of primary motor cortex with a biphasic pulse activates two independent sets of excitable neurones. Brain Stimulat. 2018;11:558–65. https://doi.org/10.1016/j.brs.2018.01.001

63. Ciccone R, Franco C, Piccialli I, Boscia F, Casamassa A, De Rosa V, et al. Amyloid β-Induced Upregulation of Nav1.6 Underlies Neuronal Hyperactivity in Tg2576 Alzheimer’s Disease Mouse Model. Sci Rep. 2019;9:13592. https://doi.org/10.1038/s41598-019-50018-1

64. Gómez-Isla T, Price JL, McKeel DW, Morris JC, Growdon JH, Hyman BT. Profound loss of layer II entorhinal cortex neurons occurs in very mild Alzheimer’s disease. J Neurosci Off J Soc Neurosci. 1996;16:4491–500. https://doi.org/10.1523/JNEUROSCI.16-14-04491.1996

65. Stokes MG, Chambers CD, Gould IC, Henderson TR, Janko NE, Allen NB, et al. Simple Metric For Scaling Motor Threshold Based on Scalp-Cortex Distance: Application to Studies Using Transcranial Magnetic Stimulation. J Neurophysiol. 2005;94:4520–7. https://doi.org/10.1152/jn.00067.2005

66. Schambra HM, Ogden RT, Martínez-Hernández IE, Lin X, Chang YB, Rahman A, et al. The reliability of repeated TMS measures in older adults and in patients with subacute and chronic stroke. Front Cell Neurosci [Internet]. Frontiers Research Foundation; 2015 [cited 2020 July 6];9. https://doi.org/10.3389/fncel.2015.00335

67. Devanne H, Lavoie BA, Capaday C. Input-output properties and gain changes in the human corticospinal pathway: Exp Brain Res. 1997;114:329–38. https://doi.org/10.1007/PL00005641

68. Ridding MC, Rothwell JC. Stimulus/response curves as a method of measuring motor cortical excitability in man. Electroencephalogr Clin Neurophysiol Mot Control. 1997;105:340–4. https://doi.org/10.1016/S0924-980X(97)00041-6

69. Li S, Hong S, Shepardson NE, Walsh DM, Shankar GM, Selkoe D. Soluble Oligomers of Amyloid β Protein Facilitate Hippocampal Long-Term Depression by Disrupting Neuronal Glutamate Uptake. Neuron. 2009;62:788–801. https://doi.org/10.1016/j.neuron.2009.05.012

70. Hatch RJ, Wei Y, Xia D, Götz J. Hyperphosphorylated tau causes reduced hippocampal CA1 excitability by relocating the axon initial segment. Acta Neuropathol (Berl). 2017;133:717–30. https://doi.org/10.1007/s00401-017-1674-1

71. Miller EC, Teravskis PJ, Dummer BW, Zhao X, Huganir RL, Liao D. Tau phosphorylation and tau mislocalization mediate soluble Aβ oligomer‐induced AMPA glutamate receptor signaling deficits. Eur J Neurosci. 2014;39:1214–24. https://doi.org/10.1111/ejn.12507

72. Busche MA, Wegmann S, Dujardin S, Commins C, Schiantarelli J, Klickstein N, et al. Tau impairs neural circuits, dominating amyloid-β effects, in Alzheimer models in vivo. Nat Neurosci. 2019;22:57–64. https://doi.org/10.1038/s41593-018-0289-8

73. Menkes-Caspi N, Yamin HG, Kellner V, Spires-Jones TL, Cohen D, Stern EA. Pathological Tau Disrupts Ongoing Network Activity. Neuron. 2015;85:959–66. https://doi.org/10.1016/j.neuron.2015.01.025

74. Brem A-K, Di Iorio R, Fried PJ, Oliveira-Maia AJ, Marra C, Profice P, et al. Corticomotor Plasticity Predicts Clinical Efficacy of Combined Neuromodulation and Cognitive Training in Alzheimer’s Disease. Front Aging Neurosci. 2020;12:200. https://doi.org/10.3389/fnagi.2020.00200

75. Andrews-Zwilling Y, Bien-Ly N, Xu Q, Li G, Bernardo A, Yoon SY, et al. Apolipoprotein E4 causes age- and Tau-dependent impairment of GABAergic interneurons, leading to learning and memory deficits in mice. J Neurosci Off J Soc Neurosci. 2010;30:13707–17. https://doi.org/10.1523/JNEUROSCI.4040-10.2010

76. Nakamura H, Kitagawa H, Kawaguchi Y, Tsuji H. Intracortical facilitation and inhibition after transcranial magnetic stimulation in conscious humans. J Physiol. 1997;498:817–23. https://doi.org/10.1113/jphysiol.1997.sp021905

77. Braak H, Alafuzoff I, Arzberger T, Kretzschmar H, Del Tredici K. Staging of Alzheimer disease-associated neurofibrillary pathology using paraffin sections and immunocytochemistry. Acta Neuropathol (Berl). 2006;112:389–404. https://doi.org/10.1007/s00401-006-0127-z

78. Braak H, Braak E. Neuropathological stageing of Alzheimer-related changes. Acta Neuropathol (Berl). 1991;82:239–59. https://doi.org/10.1007/BF00308809

79. Barthélemy NR, Horie K, Sato C, Bateman RJ. Blood plasma phosphorylated-tau isoforms track CNS change in Alzheimer’s disease. J Exp Med. 2020;217:e20200861. https://doi.org/10.1084/jem.20200861

80. Buracchio T, Dodge HH, Howieson D, Wasserman D, Kaye J. The Trajectory of Gait Speed Preceding Mild Cognitive Impairment. Arch Neurol [Internet]. 2010 [cited 2026 Oct 14];67. https://doi.org/10.1001/archneurol.2010.159

81. Koch G, Casula EP, Bonnì S, Borghi I, Assogna M, Minei M, et al. Precuneus magnetic stimulation for Alzheimer’s disease: a randomized, sham-controlled trial. Brain J Neurol. 2022;145:3776–86. https://doi.org/10.1093/brain/awac285

# Additional files

Additional file 1. File name: Additional file 1.docx. File format: Microsoft Word document (.docx). Title of data: Supplementary methods, supplementary results and supplementary figures. Description of data: Expanded description of the TMS recording setup and stimulation parameters, the statistical models and the supplementary results, together with Supplementary Figures 1 to 3.

Additional file 2. File name: Additional file 2.xlsx. File format: Microsoft Excel spreadsheet (.xlsx). Title of data: Supplementary tables. Description of data: Supplementary Tables 1 to 11, including the full model output for every linear and linear mixed model reported in the manuscript, one worksheet per table.

# Supplementary Materials

## Table of Contents

# Supplementary methods

## TMS-EMG recordings

All participants were enrolled at a single site under two research protocols (BIDMC IRB# 2020P-000889 and 2020P-001152) that used an identical TMS assessment protocol, and data were pooled across the two. Medication use was assessed through a structured medication review conducted by the study physician; no medication was an absolute exclusion, and eligibility was decided on a case-by-case basis considering each participant's medical history, drug dose, recent medication changes and duration of treatment, and combination with other CNS-active drugs, following published TMS safety guidelines (Rossi et al., 2009, 2021). TMS was delivered using an active-fluid cooled Cool B65 figure-of-eight coil attached to a MagPro X100 system (MagVenture, Farum, Denmark). An infrared-based frameless stereotaxic neuronavigation system (Brainsight; Rogue Research, Montreal, Canada) was used in conjunction with each participant's high-resolution T1-weighted MRI to identify the hand region of the left primary motor cortex (M1) and track TMS coil position throughout the session. Motor evoked potentials (MEPs) were recorded from the right first dorsal interosseous (FDI) muscle using surface electromyography with a Powerlab amplifier and LabChart software (ADInstruments). The motor hotspot was defined as the coil position that elicited the largest and most consistent MEPs from the FDI, using the abductor pollicis brevis as a reference (Rossini et al., 1994). Each coil wing had an outer winding diameter of 75 mm and an inner diameter of 35 mm, and the coil was positioned with the handle oriented approximately 45° from the midline. Participants were seated in a comfortable chair and, during stimulation, were asked to fixate on a point in front of them; alertness was monitored throughout, and a short break was taken if drowsiness was observed. Participants and operators wore earplugs to protect hearing. Background EMG was monitored online, and pulses were delivered only while the target (FDI) muscle was at rest.

**Resting motor threshold (rMT)** was determined for three stimulation waveforms: monophasic posterior-anterior (PA), biphasic anterior-posterior to posterior-anterior (AP-PA), and biphasic posterior-anterior to anterior-posterior (PA-AP), defined as the lowest stimulator output eliciting MEPs ≥50 μV in at least 5 of 10 trials (Rossi et al., 2009, 2021).

**The formal input/output (I/O) curve** was collected using biphasic AP-PA pulses at eight intensities from 30% to 100% MSO in 10% steps (10 MEPs per intensity). MEPs were baseline-corrected to the geometric mean at 30% MSO, and a four-parameter Boltzmann function was fitted to estimate the inflection point, maximal slope, and upper asymptote. For the rMT-normalised I/O curve, stimulation intensities were divided by each participant's biphasic AP-PA rMT, yielding a continuous intensity measure expressed as multiples of rMT. A four-parameter Boltzmann function was fitted to the individual trial-level data on this rMT-normalised scale, and the same parameters (inflection point, maximal slope, upper asymptote) were extracted. Because the dependent variable was already normalised to rMT, biphasic AP-PA rMT was not included as a covariate in statistical models of rMT-corrected parameters. Quality control criteria were applied to both raw and rMT-corrected fits, requiring a positive dynamic range, a slope parameter within a plausible range, and an inflection point within the sampled intensity range. For group-level visualisation, rMT-normalised intensities were additionally binned in 15% increments (< 0.9, 0.9 to 1.05, 1.05 to 1.2, 1.2 to 1.35, 1.35 to 1.5, >= 1.5), with geometric mean MEP calculated per bin (Ilic et al., 2002; Kemlin et al., 2019). The corticospinal recruitment slope was derived from 120 MEPs collected at each of two intensities, 120% and 135% rMT (capped at 100% MSO for individuals with rMT ≥74%), and computed as $(\text{MEP}_{135}\% - \text{MEP}_{120}\%) / (\text{SI}_{135}\% - \text{SI}_{120}\%)$, with MEP values expressed as geometric means.

**Paired-pulse TMS (ppTMS)** was delivered using monophasic PA pulses at the motor hotspot. Short-interval intracortical inhibition (SICI, Figure 1D) was assessed using an interstimulus interval (ISI) of 3 ms, with the conditioning stimulus (CS) set to 80% of rMT and the test stimulus (TS) set to 120% rMT. Intracortical facilitation (ICF, Figure 1E) was assessed using an ISI of 12 ms, with the CS set to 80% rMT and the TS set to 120% rMT. Long-interval intracortical inhibition (LICI, Figure 1F) was assessed using an ISI of 100 ms, with both the CS and TS set to 120% rMT (Kujirai et al., 1993; Valls-Solé et al., 1992;

Wassermann et al., 1996). For each participant, 15 unconditioned MEPs were collected as baseline MEPs. Paired-pulse trials for SICI, ICF, and LICI were randomized across three blocks, with each block including 10 trials per protocol, for a total of 30 paired-pulse trials per protocol. All paired-pulse measures were expressed as a percentage of the unconditioned MEP.

**Coil-to-cortex distance (CCD)** was estimated manually using the Brainsight neuronavigation system. For each participant, the distance was measured from the center of the coil surface facing the scalp to the cortical target, along a straight line perpendicular to the plane of the coil. This measure provided an estimate of the distance between the stimulating coil and the underlying cortex at the motor hotspot. CCD was included as a covariate in statistical models where appropriate to account for inter-individual differences in the physical distance between the TMS coil and cortical tissue.

## MRI

All participants underwent MR at the Beth Israel Deaconess Medical Center using a research-dedicated 3.0 Tesla GE MR750 scanner, with an optically coupled radiofrequency system and a 32-channel head coil to enhance signal-to-noise ratio. MRI sequences included a high-resolution T1-weighted anatomical scan for structural analyses and TMS neuronavigation, as well as a 3D fluid-attenuated inversion recovery (FLAIR) sequence to screen for microvascular ischemia [1]. T1-weighted images were processed using Freesurfer version 6.0 (http://surfer.nmr.mgh.harvard.edu/) following established automatic reconstruction pipelines [2,3]. All cortical surface reconstructions were subjected to rigorous quality control and manual correction by a trained raters.

## Statistical Analysis

### R packages

Data cleaning and wrangling were performed using the *janitor* package for column name standardization and the *tidyverse* suite for comprehensive data science workflows [4]. Additional data manipulation was conducted using *reshape2* for converting data between long and wide formats [5], and *rlang* for core R programming features and *tidy* evaluation within modeling pipelines [6]. Statistical modeling employed linear mixed-effects models using *lme4* [7] with p-values obtained through *lmerTest* [8], supplemented by *MASS* for robust regression and generalized linear models [9], and *robustbase* for basic robust statistics [10]. Post-hoc analyses utilized *emmeans* for estimated marginal means [11], while model results were tidied using *broom.mixed* [12]. Statistical testing was conducted with *rstatix* for pipe-friendly statistical analysis [13], and *finalfit* for elegant regression results tables [14]. Relative importance analysis was performed using *relaimpo* [15]. Data visualization was created using *ggpubr* for publication-ready plots [13], *ggeffects* for visualizing model effects [16]. Multiple plots were combined using *patchwork* [17], correlation matrices visualized with *corrplot* [18], and specialized statistical plots created with *sjPlot* [19]. Data import was handled by *readxl* for Excel files [20], while dynamic reporting utilized *knitr* [21] and complex table creation employed *kableExtra* [22]. Parallel processing was implemented through the *future* framework [23] with *furrr* [24]. Type III tests for linear models were computed with car [25], residual variances were compared between groups with nlme [26] and Cohen's d and its 95% confidence interval were computed from the t statistic with effectsize [27].

## Primary Aim: Assess the Impact of Aβ42/Aβ40 levels on Corticospinal Excitability

Participants were stratified into high and low Aβ risk groups using a threshold of 0.10 for the plasma Aβ42/Aβ40 ratio, based on prior work demonstrating high sensitivity and specificity for identifying amyloid PET positivity in cognitively unimpaired individuals. Population characteristics by Aβ risk group are presented in Table 2. We tested our primary hypothesis with the following approach:

- Resting Motor Thresholds (rMTs): We built a linear mixed model pooling all rMTs,monophasic PA, biphasic AP-PA, and biphasic PA-AP, as the dependent variable. We used Aβ risk group (two-level factor: High Aβ risk or Low Aβ risk) as the main predictor in interaction with waveform type (three-level factor: monophasic PA, biphasic AP-PA, or biphasic PA-AP). Age, sex (two-level factor: Male or Female), APOE ε4 carrier status (three-level factor: ε2/ε3-ε4, ε3/ε3, and ε3/ε4), body mass index (BMI), glycated hemoglobin (hemoglobin A1c, HBA1C), homeostatic model assessment of insulin resistance (HOMA-IR), resting heart rate, and CCD were included as control predictors. All continuous predictors were standardized prior to model fitting. A random intercept for participants was included. To optimize the model, we performed backward elimination by first fitting the full model and then progressively removing factors that had a P value $> 0.05$ (Type III tests, Wald chi-square for linear mixed models and F for linear models, R package car), starting from the highest value. The main predictor (Aβ risk group) was protected from elimination, but the interaction term could be removed if non-significant. Elimination stopped when all removable terms had $P < 0.05$. The terms of the final models were tested with Type III F-tests, with Satterthwaite degrees of freedom for linear mixed models and sum-to-zero contrasts for linear models. Significant interactions were decomposed using estimated marginal means with simple effects testing to examine Aβ status effects within each rMT type.

- Paired-pulse TMS (ppTMS): We followed a similar procedure as for rMT, but fitting a separate linear mixed model for each ppTMS measure (i.e., SICI, LICI, and ICF). The dependent variable for each model was the $\log_{10}$-transformed ppTMS ratio. Covariates included age, sex, APOE ε4 carrier status, BMI, HBA1C, HOMA-IR and resting heart rate. A random intercept for participants was included. Note that rMT and CCD were not included as covariates. Backward elimination was applied using the same approach as described above.
- Corticospinal Recruitment Slope: Here we recorded 120 MEPs at stimulation intensities of 120% and 135% of biphasic AP-PA rMT (or at 100% maximum stimulator output for individuals with rMT ≥ 74% MSO, with the formula corrected accordingly). For each intensity level, we computed the geometric mean MEP. The recruitment gain slope was computed as $(MEP_{135}\% - MEP_{120}\%) / (SI_{135}\% - SI_{120}\%)$, where MEP values represent the geometric mean at each intensity and SI represents the stimulation intensity in % MSO, set as a percentage of biphasic AP-PA rMT. We followed the same backward elimination procedure as for rMTs, but fitting a linear model instead of a linear mixed model since we had one observation per participant. The dependent variable was square-root-transformed after shifting all values by the smallest negative value to meet the normality assumption. Covariates included age, sex, APOE ε4 carrier status, BMI, HBA1C, HOMA-IR and resting heart rate. Note that rMT and CCD were not included as covariates because the gain slope is already an rMT-normalized, relative measure.

- I/O Curve Parameters: For the I/O curve parameters (upper asymptote, maximal slope and inflection point), we followed the same backward elimination procedure as for the gain slope, fitting a linear model with one observation per participant. The dependent variable was each I/O curve parameter in turn, and covariates included age, sex, APOE ε4 carrier status, BMI, HBA1C, HOMA-IR, resting heart rate, and biphasic AP-PA rMT (as an additional covariate to account for baseline excitability). CCD was not included as a covariate.
- rMT-normalized I/O Curve Analysis: For the rMT-normalized I/O curve analysis, we tested for differences in mean MEP amplitudes between Aβ risk groups using a linear mixed-effects model. The model included fixed effects of Aβ risk group, normalized stimulation intensity (%MSO/rMT treated as a six-level categorical factor: $< 0.9$, 0.9–1.05, 1.05–1.2, 1.2–1.35, 1.35–1.5, $\geq 1.5$), and their interaction (Group × %MSO/rMT). Age, sex, APOE ε4 carrier status, and BMI were included as covariates. The model incorporated random intercepts at the participant level. MEP values were $\log_{10}$-transformed to meet the normality assumption. Backward elimination was applied using the same approach as described above.

## Exploratory Aim: Assess the Impact of %p-tau181 and %p-tau217 levels on Corticospinal Excitability

Our second set of hypotheses relates to blood-based pTau181 and pTau217. We hypothesized that a linear relationship with TMS-derived measures of corticospinal excitability would exist, such that higher excitability relates to higher pTau. These exploratory analyses applied the same modeling approach as above, but with each biomarker as the main predictor (instead of Aβ risk group), including an interaction between the marker and Aβ risk group.

## Outlier Detection

Prior to all analyses, statistical outliers were identified and removed using a 3 × interquartile range (IQR) criterion. For each dependent variable, values below $Q1 - 3 \times IQR$ or above $Q3 + 3 \times IQR$ were excluded from subsequent analyses.

## P-value Adjustments

For all models in which Aβ status served as the predictor of TMS measures (primary aim), model-level p-values (from Type III tests) were not adjusted for multiple comparisons. Because the tau analyses were exploratory, the p values of the tau term and of its interaction with Aβ risk group are reported both uncorrected and corrected for multiple comparisons with the false discovery rate (FDR) procedure [28]. The correction was applied separately to %p-tau181 and %p-tau217, across the terms of the final models (12 and 15 tests, respectively), and the FDR-corrected p values are reported in Supplementary Tables 2 to 10. When a significant interaction or main effect required post-hoc testing (e.g., simple effects to examine Aβ status effects within each rMT waveform type), the post-hoc comparisons were treated as sensitivity analyses of what drives the effect. They are reported as estimates with 95% confidence intervals (CI) and Cohen's d with 95% CI.

## Between-session Reliability of rMT

Repeated rMT measurements from separate days (up to six visits across the two studies) were used to estimate intraclass correlation coefficients from random intercept models, with 95% confidence intervals from a parametric bootstrap (1000 resamples). Day-to-day variability was compared between Aβ risk groups with the Wilcoxon rank-sum test on each participant's standard deviation across sessions and with a likelihood-ratio test comparing a model with one residual variance against a model with a separate residual variance for each group (Supplementary Table 11 and Supplementary Figure 3).

# Supplementary Results

## Demographic

The two groups were similar in age (mean age: 69.0 vs. 71.2 years; $p = 0.179$) and body-mass index (BMI, 27.6 vs. 27.6; $p = 0.978$). The proportion of women was higher in the low Aβ risk group (70.0%) compared to the high-risk group (41.4%), though this was not significant ($p = 0.051$). There were no significant group differences in race ($p = 0.854$), ethnicity ($p = 0.986$), handedness ($p = 0.196$), or education level ($p = 0.359$). Most participants identified as White (84.7%) and non-Hispanic/Latino (98.3%) and were predominantly right-handed (89.8%). Education was generally high across the sample, with 15.8% holding a bachelor's degree, 42.1% a master's degree, and 17.5% a doctorate. Resting heart rate did not differ between groups (67.1 vs. 64.0 bpm; $p = 0.287$). Metabolic markers showed trending but non-significant differences, with high Aβ risk participants exhibiting slightly higher HbA1c (5.33 vs. 5.50%; $p = 0.066$) and HOMA-IR (1.50 vs. 2.31; $p = 0.063$). A significant group difference was observed in APOE genotype distribution ($p = 0.003$), with 34.5% of high-risk participants carrying the ε3/ε4 genotype, compared to just 3.3% in the low-risk group. High Aβ risk participants also showed significantly elevated levels of phosphorylated tau biomarkers: %p-tau181 ($p = 0.002$) and %p-tau217 ($p = 0.001$). While not statistically significant, high Aβ risk individuals tended to show lower MMSE ($p = 0.081$), and lower GDS scores ($p = 0.194$). Two participants (both in the high Aβ risk group) had a CDR of 0.5, while all remaining participants had a CDR of 0.

## Statistical Outliers Report

Outliers were identified using the 3×IQR rule. For raw I/O curve parameters, only the maximum slope variable revealed one statistical outlier (lower bound [Q1 - 3×IQR]: -280.127; upper bound [Q3 + 3×IQR]: 596.757; IQR: 125.269; excluded value: 1029.671). No outliers were detected for the raw I/O upper asymptote or inflection point. For rMT-corrected I/O curve parameters, one outlier was detected for the upper asymptote (lower bound: -5851.660; upper bound: 12741.208; IQR: 2656.124; $n = 1$ excluded) and three outliers were detected for the maximum slope (lower bound: -16267.295; upper bound: 35707.552; IQR: 7424.978; $n = 3$ excluded). No outliers were detected for the rMT-corrected inflection point.

## Primary Aim: Assess the Impact of Aβ42/Aβ40 levels on Corticospinal Excitability

**The association between Aβ risk and rMT depends on waveform.** The linear mixed model revealed a significant effect of the interaction between Aβ risk group and waveform type ($p = 0.020$), indicating that the effect of Aβ risk on resting motor threshold depends on the TMS waveform used. CCD showed a significant main effect ($p = 0.001$). Other terms were removed through backward elimination. Post-hoc comparisons showed lower rMT in the high Aβ risk group for all three waveforms. The difference was largest for monophasic PA stimulation (6.7% MSO, 95% CI 0.2 to 13.2; Cohen's $d = 0.50$) and smaller for biphasic AP-PA (3.4% MSO, 95% CI −3.0 to 9.8; $d = 0.28$) and biphasic PA-AP stimulation (3.6% MSO, 95% CI −2.8 to 10.0; $d = 0.29$). See Figure 2A and Supplementary Table 2 for details.

**Recruitment slope is higher in high Aβ risk group.** The linear model revealed a significant main effect of Aβ risk status on corticospinal recruitment slope ($p = 0.041$) indicating faster corticospinal motor recruitment in individuals at high risk for brain amyloid accumulation. Other terms were removed through backward elimination. See Figure 2B and Supplementary Table 3 for details.

**Raw I/O curve upper asymptote is not associated with Aβ risk.** The linear model did not show a significant main effect of Aβ risk status on the raw I/O curve upper asymptote ($p = 0.120$). Biphasic AP-PA rMT showed a significant effect ($p < 0.001$). Other terms were removed through backward elimination. See Supplementary Table 9 for details.

**The association between Aβ risk and the rMT-normalized I/O curve depends on stimulation intensity.** The linear mixed model revealed a significant interaction effect of Aβ risk status and %MSO/rMT bin ($p = 0.040$). %MSO/rMT bin showed a significant main effect ($p < 0.001$). Other terms were removed through backward elimination. Post-hoc comparisons showed that the largest group difference was in the 1.2 to 1.35 %MSO/rMT bin, with larger MEPs in the low Aβ risk group (0.20 log10 units, 95% CI 0.04 to 0.35; Cohen's $d = 0.39$). See Supplementary Table 10 for details.

**No evidence of relationship between SICI, ICF, LICI, I/O max slope, I/O 50% point and Aβ risk.** The linear mixed models did not reveal any significant effect of Aβ risk group for SICI ($p = 0.503$), ICF ($p = 0.708$), or LICI ($p = 0.879$). For ICF, BMI ($p = 0.014$) and HOMA-IR ($p = 0.001$) showed significant effects. All other terms were removed through backward elimination. Similarly, linear models for I/O max slope ($p = 0.605$) and I/O 50% point ($p = 0.532$) showed no significant effect of Aβ risk group. For I/O max slope, HOMA-IR ($p = 0.011$) and biphasic AP-PA rMT ($p < 0.001$) showed significant effects. For I/O 50% point, both BMI ($p = 0.009$) and biphasic AP-PA rMT ($p < 0.001$) showed significant effects. Other terms were removed through backward elimination. See Supplementary Tables 4-8.

## Exploratory Aim: Assess the Impact of %p-tau181 and %p-tau217 levels on Corticospinal Excitability

### %p-tau181 Relationships with TMS Measures

**%p-tau181 is associated with rMT.** The linear mixed model revealed a significant main effect of plasma %p-tau181 ratio on rMT ($p = 0.027$, FDR-corrected $p = 0.107$), indicating that higher tau phosphorylation is associated with altered corticospinal excitability. Significant main effects were observed for waveform type ($p < 0.001$), CCD ($p < 0.001$), and BMI ($p = 0.036$). Other terms were removed through backward elimination. See Figure 3 and Supplementary Table 2.

**%p-tau181 is associated with the rMT-corrected I/O curve upper asymptote**. The linear model revealed a significant association between plasma %p-tau181 ratio and the rMT-corrected I/O curve upper asymptote ($p = 0.004$, FDR-corrected $p = 0.048$), with no covariates retained after backward elimination, indicating that higher tau phosphorylation is associated with stronger above-threshold MEP responses (i.e., stronger above-threshold reactivity). For the raw I/O curve, the association did not reach significance ($p = 0.058$, FDR-corrected $p = 0.173$), with biphasic AP-PA rMT ($p = 0.001$) retained after backward elimination. See Figure 4 and Supplementary Table 9.

**%p-tau181 is associated with rMT-corrected I/O curve inflection point.** For the raw I/O curve, %p-tau181 was not significantly associated with the inflection point ($p = 0.535$), with BMI ($p = 0.040$) and biphasic AP-PA rMT ($p < 0.001$) retained as significant covariates. However, when the I/O curve was normalized to rMT, %p-tau181 showed a significant association with the inflection point ($p = 0.012$, FDR-corrected $p = 0.069$), with no covariates retained after backward elimination. Because the rMT-corrected inflection point is expressed relative to each participant's rMT, this association may partly reflect the association between %p-tau181 and lower rMT. See Figure 4E-F and Supplementary Table 7.

**No relationships between %p-tau181 and other TMS measures.** Linear models did not reveal significant effects of %p-tau181 on corticospinal recruitment slope ($p = 0.447$), SICI ($p = 0.742$), or LICI ($p = 0.596$). For ICF, APOE ε4 carrier status ($p = 0.011$) and HOMA-IR ($p < 0.001$) showed significant effects, but %p-tau181 was not significant ($p = 0.456$). For the raw I/O maximum slope, HOMA-IR ($p = 0.011$) and biphasic AP-PA rMT ($p = 0.003$) showed significant effects, but %p-tau181 was not significant ($p = 0.782$). For the rMT-corrected I/O maximum slope, %p-tau181 was also not significant ($p = 0.628$). The linear mixed model for rMT-normalized I/O curve revealed a significant interaction between Aβ risk status and %MSO/rMT bin ($p = 0.030$). See Supplementary Tables 3-10.

## %p-tau217 Relationships with TMS Measures

**%p-tau217 is associated with rMT-corrected I/O curve inflection point**. When the I/O curve was normalized to rMT, %p-tau217 was significantly associated with the inflection point ($p = 0.024$, FDR-corrected $p = 0.162$), with no covariates retained after backward elimination. In the raw I/O analysis, the linear model revealed a significant interaction between %p-tau217 and Aβ risk group ($p = 0.042$, FDR-corrected $p = 0.162$), indicating that the relationship between %p-tau217 and the raw I/O inflection point varied by Aβ risk status; BMI ($p = 0.018$) and biphasic AP-PA rMT ($p < 0.001$) also showed significant effects. Post-hoc simple slopes had opposite directions in the two groups, with confidence intervals that included zero (low Aβ risk, −2.39, 95% CI −5.31 to 0.53; high Aβ risk, 0.89, 95% CI −0.52 to 2.29). See Figure 4G-H and Supplementary Table 7.

**%p-tau217 is associated with ICF in the high Aβ risk group**. The linear mixed model revealed a significant interaction between Aβ risk group and %p-tau217 on ICF ($p = 0.043$, FDR-corrected $p = 0.162$), with BMI ($p = 0.010$) retained as a significant covariate and HOMA-IR ($p = 0.058$) and Aβ risk ($p = 0.060$) trending. Post-hoc simple slope analysis showed a negative association between %p-tau217 and ICF in the high Aβ risk group (estimate = −0.047, 95% CI −0.082 to −0.013; Cohen's $d = −0.95$) and no clear association in the low Aβ risk group (estimate = 0.051, 95% CI −0.035 to 0.136; $d = 0.41$). See Figure 5 and Supplementary Table 6.

**%p-tau217 has a trending association with LICI**. The linear mixed model revealed a significant interaction between Aβ risk group and %p-tau217 ($p = 0.025$, FDR-corrected $p = 0.162$), indicating that the relationship between %p-tau217 and LICI varies by Aβ risk status. Post-hoc simple slope analysis showed a negative association for the low Aβ risk group (estimate = −0.209, 95% CI −0.411 to −0.006; Cohen's $d = −0.66$) and no clear association for the high Aβ risk group (estimate = 0.041, 95% CI −0.035 to 0.117; $d = 0.35$). See Supplementary Table 5.

**No relationships between %p-tau217 and other TMS measures**. Linear models did not reveal significant effects of %p-tau217 on rMT ($p = 0.516$), corticospinal recruitment slope ($p = 0.400$), or SICI ($p = 0.590$). For the raw I/O upper asymptote, %p-tau217 was not significant ($p = 0.865$), and this remained non-significant in the rMT-corrected analysis ($p = 0.353$). For the raw I/O maximum slope, %p-tau217 was not significant ($p = 0.662$), with HOMA-IR ($p = 0.009$) and biphasic AP-PA rMT ($p = 0.002$) retained as significant covariates. For the rMT-corrected I/O maximum slope, %p-tau217 was also not significant ($p = 0.834$), with no covariates retained after backward elimination. The linear mixed model for rMT-normalized I/O curve revealed a significant interaction between Aβ risk status and %MSO/rMT bin ($p = 0.009$), but post-hoc analyses were not performed to decompose this interaction. See Supplementary Tables 2-10. See Figures 2-5, and Supplementary Tables 2-10 for complete statistical details.

## Between-session Reliability of rMT

**rMT is reliable across sessions.** Between-session reliability was good to excellent for all three waveforms (intraclass correlation coefficient: monophasic PA, 0.92; biphasic AP-PA, 0.87; biphasic PA-AP, 0.86), and rMT did not change systematically across visits (all $p > 0.33$). Day-to-day variability was similar in the two Aβ risk groups for monophasic PA rMT (Wilcoxon test, $p = 0.93$; likelihood-ratio test, $p = 0.13$) and biphasic AP-PA rMT ($p = 0.39$ and $p = 0.93$). For biphasic PA-AP rMT, one of the two tests indicated slightly larger variability in the low Aβ risk group (likelihood-ratio test, $p = 0.020$; Wilcoxon test, $p = 0.47$). See Supplementary Table 11 and Supplementary Figure 3.

# Supplementary Discussion

## Plasma tau biomarkers and excitability

Among the three plasma biomarkers examined, %p-Tau181 showed the broadest pattern of association with corticospinal excitability measures. Higher %p-Tau181 was associated with lower rMT, with a larger upper asymptote of the rMT-corrected I/O curve, and with a shift in the rMT-corrected I/O inflection point, independent of Aβ status. %p-Tau217 was associated with a smaller subset of measures, showing a shift in the rMT-corrected I/O inflection point and an Aβ risk–dependent association with ICF (discussed above). The %p-Tau181 and %p-Tau217 values reflect the degree of phosphorylation at specific tau residues, normalized to total tau to account for inter-individual differences in tau production. These ratios do not directly measure neurofibrillary tangle burden but rather capture ongoing tau hyperphosphorylation in the plasma. Current evidence suggests that pTau181 rises earlier in the disease continuum and is sensitive to a broader range of pathological processes, including neuronal stress and axonal injury, as reflected by its correlation with neurofilament light and its associations across neurodegenerative conditions beyond AD [29–31]. In contrast, %p-Tau217shows a tighter correspondence with amyloid PET and tau PET positivity, increasing with greater specificity for AD-related pathology [32–34]. In our high Aβ risk group, both %p-Tau181 %p-Tau217 were significantly elevated, consistent with downstream tau phosphorylation driven by amyloid pathology. However, the broader %p-Tau181 associations with excitability measures may partly reflect its sensitivity to neuronal processes that extend beyond the standard amyloid-tau synergy, such as synaptic dysfunction or early neuroinflammation. This could mean that the pTau181-excitability relationship captures a wider window of neural vulnerability than what would be detected with more amyloid-specific markers alone.

## Metabolic covariates of cortical excitability

The association between HOMA-IR and ICF is of particular interest because ICF is thought to involve NMDA-mediated glutamatergic transmission among other mechanisms [35,36]. Our sample excluded participants with diabetes but included those with prediabetes. Insulin signaling directly modulates NMDA receptor trafficking, surface expression, and synaptic plasticity in cortical and hippocampal neurons [37,38], and insulin resistance impairs these processes. The direct association we observed between HOMA-IR and ICF, using a validated index of peripheral insulin resistance, is consistent with the hypothesis that insulin–NMDA coupling contributes to facilitation at suprathreshold intensities. Insulin resistance has also been reported to reduce astrocytic glutamate uptake capacity [39], which could influence multiple excitability measures. BMI likely captures some of this insulin-related variance i.e., HOMA-IR and BMI are correlated in our sample ($r = 0.49$), but may also index additional metabolic and inflammatory processes that contribute independently, as suggested by the retention of BMI in models where HOMA-IR was not the primary metabolic covariate.

In the context of AD, these metabolic findings are important as type 2 diabetes and metabolic syndrome are established risk factors for AD and may accelerate neuropathology through chronic inflammation, oxidative stress, and cerebrovascular dysfunction [40,41]. The concept of brain insulin resistance has gained attention as a potential link between metabolic dysfunction and neurodegeneration, with evidence that insulin signaling is impaired in AD brains even without peripheral diabetes [37,42]. Our data raises the possibility that metabolic factors affect cortical neurophysiology directly, potentially before or in parallel with AD-specific pathology, though this remains to be tested in dedicated studies. Importantly, both BMI and insulin resistance are modifiable risk factors, and if these associations are confirmed, interventions targeting metabolic health could have downstream effects on cortical excitability and neurodegenerative risk.

# Supplementary Figures and Captions

**Participant flow (CONSORT)**

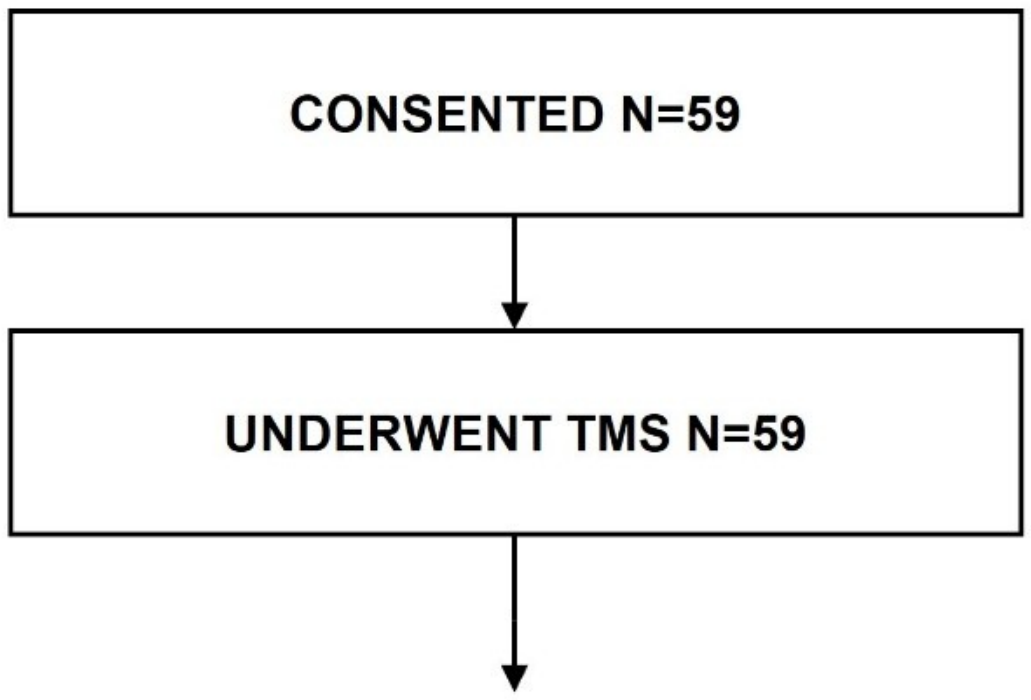

| Measure | Session 1<br>n = 44 | Session 2<br>n = 44 | Session 3<br>n = 27 | Session 4<br>n = 28 | Session 5<br>n = 28 | Session 6<br>n = 25 | TOTAL |
|---|---|---|---|---|---|---|---|
| Biphasic AP-PA rMT | 44 | 44 | 27 | 28 | 28 | 25 | **59 subj<br>196 observ** |
| Biphasic PA-AP rMT | 44 | 43 | 27 | 28 | 28 | 25 | **59 subj<br>195 observ** |
| Monophasic PA rMT | 40 | — | 25 | — | — | 24 | **54 subj<br>89 observ** |
| I/O curve (raw / rMT-corr) | 34 | — | 13 | — | — | — | **47 curves<br>After QC: 43 raw , 45 rMT** |
| Recruitment gain slope | 39 | — | — | — | — | — | **39** |
| SICI / LICI / ICF | 36 | — | 21 | — | — | 19 | **47 subj<br>76 observ** |

**Supplementary Figure 1.** Participant flow (CONSORT, Consolidated Standards of Reporting Trials, diagram). All 59 consented participants underwent transcranial magnetic stimulation (TMS). Depending on their level of participation across the two contributing studies, participants completed one to six TMS sessions. Sessions 1 and 2 were acquired in study 1 (BIDMC IRB# 2020P-000889) and sessions 3 to 6 in study 2 (BIDMC IRB# 2020P-001152); see Methods. For each measure, the table reports the number of participants contributing data in each session and, in the TOTAL column, the number of unique participants and the total number of observations pooled across sessions. Dashes indicate that the measure was not acquired in that session. Of the 47 input/output (I/O) curves collected, 43 raw and 45 resting motor threshold (rMT)-corrected Boltzmann fits passed quality control. Sample sizes for each statistical model, after listwise deletion of missing values and outlier removal, are reported in the corresponding supplementary tables. Abbreviations: AP-PA, anterior-posterior to posterior-anterior; BIDMC, Beth Israel Deaconess Medical Center; ICF, intracortical facilitation; I/O, input/output; IRB, Institutional Review Board; LICI, long-interval intracortical inhibition; n, number of participants; observ, observations; PA, posterior-anterior; PA-AP, posterior-anterior to anterior-posterior; QC, quality control; rMT, resting motor threshold; rMT-corr, rMT-corrected; SICI, short-interval intracortical inhibition; subj, subjects; TMS, transcranial magnetic stimulation.

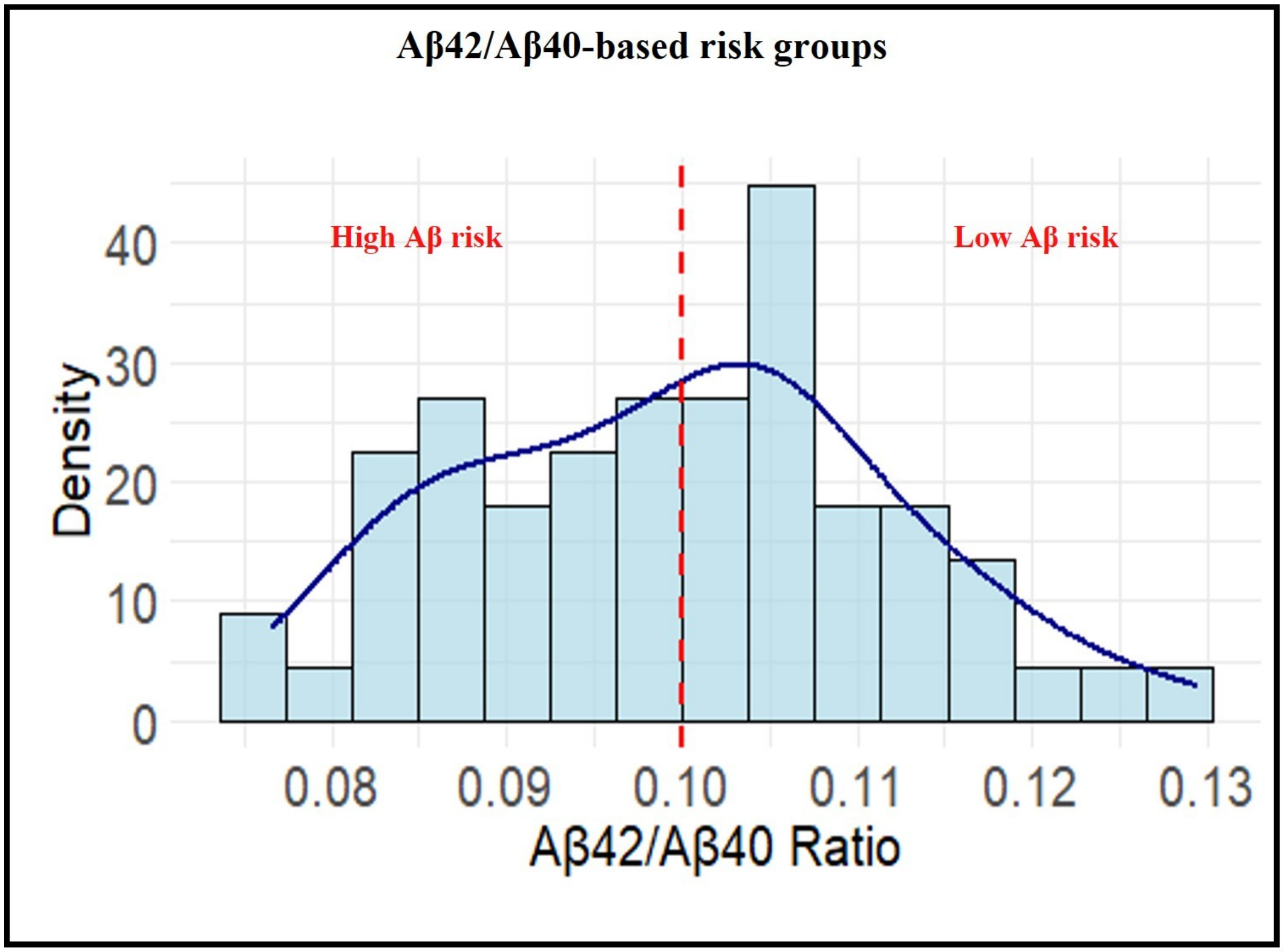

**Supplementary Figure 2.** Distribution of the plasma amyloid-β 42 to amyloid-β 40 (Aβ42/Aβ40) ratio, with the threshold of 0.10 (Rissman et al., 2024) used for risk categorization. $n = 59$ participants ($n = 30$ low Aβ risk, $n = 29$ high Aβ risk); n refers to unique participants. Abbreviations: Aβ, amyloid-β; Aβ40, amyloid-β 40; Aβ42, amyloid-β 42; n, number of participants.

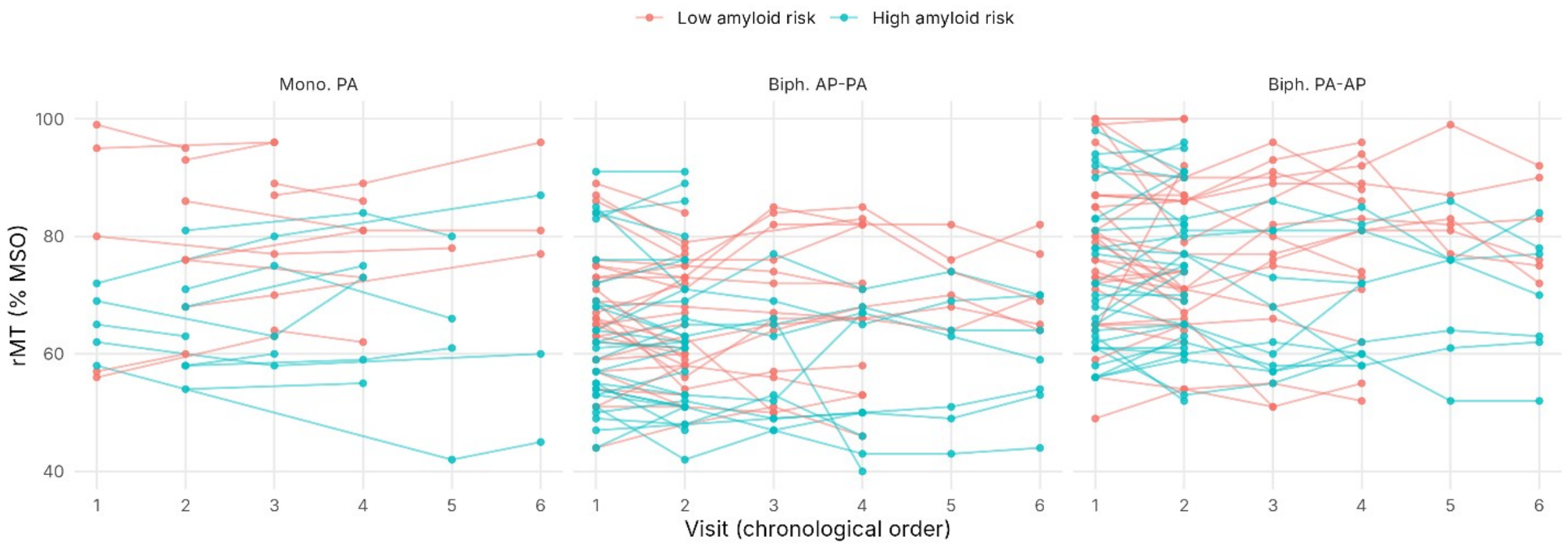

**Supplementary Figure 3.** Resting motor threshold (rMT) across visits. rMT was measured on separate days with monophasic posterior-anterior (Mono. PA), biphasic anterior-posterior to posterior-anterior (Biph. AP-PA) and biphasic posterior-anterior to anterior-posterior (Biph. PA-AP) stimulation. Participants with at least two sessions for a waveform are shown (monophasic PA, $n = 24$; biphasic AP-PA, $n = 59$; biphasic PA-AP, $n = 58$). Visits are numbered in chronological order across the two studies. Each line connects the sessions of one participant, color-coded by amyloid-β (Aβ) risk group. Reliability statistics are reported in Supplementary Table 11. Abbreviations: AP-PA, anterior-posterior to posterior-anterior; Aβ, amyloid-β; Biph., biphasic; Mono., monophasic; MSO, maximum stimulator output; n, number of participants; PA, posterior-anterior; PA-AP, posterior-anterior to anterior-posterior; rMT, resting motor threshold.

# Supplementary References

[1] Wardlaw JM, Smith EE, Biessels GJ, Cordonnier C, Fazekas F, Frayne R, et al. Neuroimaging standards for research into small vessel disease and its contribution to ageing and neurodegeneration. Lancet Neurol 2013;12:822–38. https://doi.org/10.1016/S1474-4422(13)70124-8.

[2] Fischl B. FreeSurfer. NeuroImage 2012;62:774–81. https://doi.org/10.1016/j.neuroimage.2012.01.021.

[3] Reuter M, Schmansky NJ, Rosas HD, Fischl B. Within-subject template estimation for unbiased longitudinal image analysis. NeuroImage 2012;61:1402–18. https://doi.org/10.1016/j.neuroimage.2012.02.084.

[4] Wickham H, Averick M, Bryan J, Chang W, McGowan LD, François R, et al. Welcome to the tidyverse. J Open Source Softw 2019;4:1686. https://doi.org/10.21105/joss.01686.

[5] Wickham H. Reshaping Data with the reshape Package. J Stat Softw 2007;21:1–20.

[6] Henry L, Wickham H. rlang: Functions for Base Types and Core R and “Tidyverse” Features. 2024.

[7] Bates D, Mächler M, Bolker B, Walker S. Fitting linear mixed-effects models using lme4. J Stat Softw 2015;67:1–48. https://doi.org/10.18637/jss.v067.i01.

[8] Kuznetsova A, Brockhoff PB, Christensen RHB. lmerTest package: Tests in linear mixed effects models. J Stat Softw 2017;82:1–26. https://doi.org/10.18637/jss.v082.i13.

[9] Venables WN, Ripley BD. Modern Applied Statistics with S. Fourth. New York: Springer; 2002.

[10] Maechler M, Rousseeuw P, Croux C, Todorov V, Ruckstuhl A, Salibian-Barrera M, et al. robustbase: Basic Robust Statistics. 2024.

[11] Lenth RV. emmeans: Estimated marginal means, aka least-squares means. 2024.

[12] Bolker B, Robinson D. broom.mixed: Tidying Methods for Mixed Models. 2024.

[13] Kassambara A. rstatix: Pipe-Friendly Framework for Basic Statistical Tests. 2023.

[14] Harrison E, Drake T, Pius R. finalfit: Quickly Create Elegant Regression Results Tables and Plots when Modelling. 2024.

[15] Groemping U. Relative Importance for Linear Regression in R: The Package relaimpo. J Stat Softw 2006;17:1–27.

[16] Lüdecke D. ggeffects: Tidy data frames of marginal effects from regression models. J Open Source Softw 2018;3:772. https://doi.org/10.21105/joss.00772.

[17] Pedersen TL. patchwork: The composer of plots. 2024.

[18] Wei T, Simko V. R package “corrplot”: Visualization of a Correlation Matrix. 2024.

[19] Lüdecke D. sjPlot: Data Visualization for Statistics in Social Science. 2024.

[20] Wickham H, Bryan J. readxl: Read Excel Files. 2023.

[21] Xie Y. knitr: a general-purpose package for dynamic report generation in R. 2024.

[22] Zhu H. kableExtra: Construct complex table with “kable” and pipe syntax. 2024.

[23] Bengtsson H. A Unifying Framework for Parallel and Distributed Processing in R using Futures. R J 2021;13:208–27. https://doi.org/10.32614/RJ-2021-048.

[24] Vaughan D, Dancho M. furrr: Apply Mapping Functions in Parallel using Futures. 2022.

[25] Fox J, Weisberg S. An R Companion to Applied Regression. Third. Thousand Oaks CA: Sage; 2019.

[26] Pinheiro JC, Bates DM, editors. Nonlinear Mixed-effects Models: Basic Concepts and Motivating Examples. Mix.-Eff. Models -PLUS, New York, NY: Springer; 2000, p. 273–304. https://doi.org/10.1007/0-387-22747-4_6.

[27] Ben-Shachar M, Lüdecke D, Makowski D. effectsize: Estimation of Effect Size Indices and Standardized Parameters. J Open Source Softw 2020;5:2815. https://doi.org/10.21105/joss.02815.

[28] Benjamini Y, Hochberg Y. Controlling the False Discovery Rate: A Practical and Powerful Approach to Multiple Testing. J R Stat Soc Ser B Methodol 1995;57:289–300.

[29] Janelidze S, Mattsson N, Palmqvist S, Smith R, Beach TG, Serrano GE, et al. Plasma P-tau181 in Alzheimer’s disease: relationship to other biomarkers, differential diagnosis, neuropathology and longitudinal progression to Alzheimer’s dementia. Nat Med 2020;26:379–86. https://doi.org/10.1038/s41591-020-0755-1.

[30] Karikari TK, Pascoal TA, Ashton NJ, Janelidze S, Benedet AL, Rodriguez JL, et al. Blood phosphorylated tau 181 as a biomarker for Alzheimer’s disease: a diagnostic performance and prediction modelling study using data from four prospective cohorts. Lancet Neurol 2020;19:422–33. https://doi.org/10.1016/S1474-4422(20)30071-5.

[31] Karikari TK, Ashton NJ, Brinkmalm G, Brum WS, Benedet AL, Montoliu-Gaya L, et al. Blood phospho-tau in Alzheimer disease: analysis, interpretation, and clinical utility. Nat Rev Neurol 2022;18:400–18. https://doi.org/10.1038/s41582-022-00665-2.

[32] Ashton NJ, Brum WS, Di Molfetta G, Benedet AL, Arslan B, Jonaitis E, et al. Diagnostic Accuracy of a Plasma Phosphorylated Tau 217 Immunoassay for Alzheimer Disease Pathology. JAMA Neurol 2024;81:255. https://doi.org/10.1001/jamaneurol.2023.5319.

[33] Palmqvist S, Janelidze S, Quiroz YT, Zetterberg H, Lopera F, Stomrud E, et al. Discriminative Accuracy of Plasma Phospho-tau217 for Alzheimer Disease vs Other Neurodegenerative Disorders. JAMA 2020;324:772. https://doi.org/10.1001/jama.2020.12134.

[34] Salvadó G, Ossenkoppele R, Ashton NJ, Beach TG, Serrano GE, Reiman EM, et al. Specific associations between plasma biomarkers and postmortem amyloid plaque and tau tangle loads. EMBO Mol Med 2023;15:e17123. https://doi.org/10.15252/emmm.202217123.

[35] Paulus W, Classen J, Cohen LG, Large CH, Di Lazzaro V, Nitsche M, et al. State of the art: Pharmacologic effects on cortical excitability measures tested by transcranial magnetic stimulation. Brain Stimulat 2008;1:151–63. https://doi.org/10.1016/j.brs.2008.06.002.

[36] Ziemann U, Reis J, Schwenkreis P, Rosanova M, Strafella A, Badawy R, et al. TMS and drugs revisited 2014. Clin Neurophysiol 2015;126:1847–68. https://doi.org/10.1016/j.clinph.2014.08.028.

[37] Arnold SE, Arvanitakis Z, Macauley-Rambach SL, Koenig AM, Wang H-Y, Ahima RS, et al. Brain insulin resistance in type 2 diabetes and Alzheimer disease: concepts and conundrums. Nat Rev Neurol 2018;14:168–81. https://doi.org/10.1038/nrneurol.2017.185.

[38] Kullmann S, Heni M, Hallschmid M, Fritsche A, Preissl H, Häring H-U. Brain Insulin Resistance at the Crossroads of Metabolic and Cognitive Disorders in Humans. Physiol Rev 2016;96:1169–209. https://doi.org/10.1152/physrev.00032.2015.

[39] Bak LK, Schousboe A, Waagepetersen HS. The glutamate/GABA-glutamine cycle: aspects of transport, neurotransmitter homeostasis and ammonia transfer. J Neurochem 2006;98:641–53. https://doi.org/10.1111/j.1471-4159.2006.03913.x.

[40] Arvanitakis Z, Capuano AW, Bennett DA, Barnes LL. Body Mass Index and Decline in Cognitive Function in Older Black and White Persons. J Gerontol Ser A 2018;73:198–203. https://doi.org/10.1093/gerona/glx152.

[41] Kivipelto M, Mangialasche F, Ngandu T. Lifestyle interventions to prevent cognitive impairment, dementia and Alzheimer disease. Nat Rev Neurol 2018;14:653–66. https://doi.org/10.1038/s41582-018-0070-3.

[42] Talbot K, Wang H-Y, Kazi H, Han L-Y, Bakshi KP, Stucky A, et al. Demonstrated brain insulin resistance in Alzheimer’s disease patients is associated with IGF-1 resistance, IRS-1 dysregulation, and cognitive decline. J Clin Invest 2012;122:1316–38. https://doi.org/10.1172/JCI59903.

# Supplementary Table 1. Descriptive statistics for neurophysiological measures.

Resting motor threshold (rMT) was assessed under three TMS configurations: monophasic posterior-anterior (Mono. PA), biphasic anterior-posterior to posterior-anterior (Biph. AP-PA), and biphasic posterior-anterior to anterior-posterior (Biph. PA-AP). Corticospinal recruitment was characterized using raw I/O curves (stimulation intensity in % MSO) and rMT-corrected I/O curves (stimulation intensity normalized to each participant's biphasic AP-PA rMT). Boltzmann curve parameters (upper asymptote, maximum slope, inflection point) were extracted from both raw and rMT-corrected curves for participants passing quality control criteria. rMT-normalized I/O bins represent mean MEP amplitudes at each intensity level expressed as a multiple of rMT. Paired-pulse measures (SICI, LICI, ICF) are expressed as the ratio of conditioned to unconditioned MEP amplitude. Abbreviations: AP-PA, anterior-posterior to posterior-anterior; Biph., biphasic; ICF, intracortical facilitation; I/O, input/output; LICI, long-interval intracortical inhibition; MEP, motor evoked potential; Mono., monophasic; MSO, maximum stimulator output; mV, millivolt; N, number; Obs, observations; PA, posterior-anterior; PA-AP, posterior-anterior to anterior-posterior; rMT, resting motor threshold; SD, standard deviation; SICI, short-interval intracortical inhibition; Subj, subjects; TMS, transcranial magnetic stimulation; μV, microvolt.

| Measure | Mean | SD | N Subjects | Total Obs | Mean Obs/Subj | SD Obs/Subj | N Range |
|---|---|---|---|---|---|---|---|
| Mono. PA (%MSO) | 73.42 | 13.71 | 54 | 89 | 1.65 | 0.8 | 1 to 3 |
| Biph. AP-PA (%MSO) | 64.24 | 11.8 | 59 | 196 | 3.32 | 1.61 | 2 to 6 |
| Biph. PA-AP (%MSO) | 74.86 | 12.94 | 59 | 195 | 3.31 | 1.63 | 1 to 6 |
| Recruitment slope (mV/%MSO) | 0.1 | 0.08 | 39 | 39 | 1 | 0 | 1 to 1 |
| SICI (test MEP/ base. MEP) | 1.428 | 0.784 | 47 | 76 | 1.62 | 0.82 | 1 to 3 |
| LICI (test MEP/ base. MEP) | 0.302 | 0.333 | 47 | 76 | 1.62 | 0.82 | 1 to 3 |
| ICF (test MEP/ base. MEP) | 0.651 | 0.5 | 47 | 76 | 1.62 | 0.82 | 1 to 3 |
| Raw I/O Upper Asymptote (µV) | 3597.023 | 2090.099 | 43 | 43 | 1 | 0 | 1 to 1 |
| Raw I/O Max Slope (µV/%MSO) | 186.928 | 177.552 | 43 | 43 | 1 | 0 | 1 to 1 |
| Raw I/O Inflection Point (% MSO) | 79.075 | 9.783 | 43 | 43 | 1 | 0 | 1 to 1 |
| rMT I/O Upper Asymptote (µV) | 4567.224 | 7205.563 | 45 | 45 | 1 | 0 | 1 to 1 |
| rMT I/O Max Slope (µV/%MSO) | 14126.725 | 20299.141 | 45 | 45 | 1 | 0 | 1 to 1 |
| rMT I/O Inflection Point (% MSO/rMT) | 1.285 | 0.162 | 45 | 45 | 1 | 0 | 1 to 1 |
| rMT-norm. I/O Bin: < 0.9 (µV) | 90.95 | 18.786 | 47 | 47 | 1 | 0 | 1 to 1 |
| rMT-norm. I/O Bin: 0.9 — 1.05 (µV) | 170.031 | 137.864 | 41 | 41 | 1 | 0 | 1 to 1 |
| rMT-norm. I/O Bin: 1.05 — 1.2 (µV) | 649.646 | 754.168 | 45 | 45 | 1 | 0 | 1 to 1 |
| rMT-norm. I/O Bin: 1.2 — 1.35 (µV) | 1361.62 | 980.561 | 42 | 42 | 1 | 0 | 1 to 1 |
| rMT-norm. I/O Bin: 1.35 — 1.5 (µV) | 2335.054 | 1312.97 | 35 | 35 | 1 | 0 | 1 to 1 |
| rMT-norm. I/O Bin: >= 1.5 (µV) | 3398.729 | 1438.645 | 31 | 31 | 1 | 0 | 1 to 1 |

*Model-specific sample sizes (N after listwise deletion of missing values) are given in the header of each model in Supplementary Tables 2 to 10 and are summarized in Supplementary Figure 1 (CONSORT diagram).*

# Supplementary Table 2. Optimized linear mixed models examining associations between resting motor threshold and Alzheimer's disease biomarkers in cognitively unimpaired older adults.

Linear mixed model analyses with pooled resting motor threshold (rMT) values across TMS waveforms (monophasic PA, biphasic AP-PA, biphasic PA-AP) as the dependent variable. Models examined the following primary predictors: A) Plasma Aβ42/Aβ40 risk status (high risk <0.10 vs. low risk ≥0.10), B) Plasma %-tau181 ratio, C) Plasma %-tau217 ratio. Each model included the interaction between the primary predictor and waveform type (three-level within-subject factor). Initial models included age, sex, APOE ε4 carrier status, BMI, HbA1c, HOMA-IR, resting heart rate, and coil-to-cortex distance (CCD) as control predictors, with all continuous variables standardized. Models were optimized through backward elimination, retaining the main predictor regardless of significance. Random intercepts were included for participants. Results of the models are shown as Type III ANOVA with retained predictors after optimization. Post-hoc analyses examined biomarker effects within each waveform type using estimated marginal means for categorical predictors (Aβ risk status) and simple slope analysis for continuous predictors (tau ratios). Post-hoc comparisons were treated as sensitivity analyses and are reported as estimates and Cohen's d, each with its 95% confidence interval, without p values. The tau models (B and C) were exploratory. For these models, the p values of the tau term and of its interaction with Aβ risk group are also reported after correction for multiple comparisons with the false discovery rate procedure (FDR p), applied separately to the %-tau181 terms (12 tests) and to the %-tau217 terms (15 tests) of the final models in Supplementary Tables 2 to 10. Effect size measures are estimated only for significant terms. Abbreviations: ANOVA, analysis of variance; AP-PA, anterior-posterior to posterior-anterior; APOE, apolipoprotein E; Aβ, amyloid-β; Aβ40, amyloid-β 40; Aβ42, amyloid-β 42; BMI, body mass index; CI, confidence interval; d, Cohen's d; DenDF, denominator degrees of freedom; df, degrees of freedom; F value, F statistic; FDR p, p value corrected with the false discovery rate procedure; HbA1c, glycated hemoglobin; HOMA-IR, homeostatic model assessment of insulin resistance; lower.CL and upper.CL, lower and upper limits of the 95% confidence interval; Mean Sq, mean square; N, number of participants; NumDF, numerator degrees of freedom; obs, observations; pR2, partial $R^2$, the proportion of variance explained by a given term; p val., p value; SE, standard error; Sum Sq, sum of squares; %-tau181, ratio of phosphorylated to non-phosphorylated tau at threonine 181; %-tau217, ratio of phosphorylated to non-phosphorylated tau at threonine 217; β std., standardized beta estimate; Biph., biphasic; CCD, coil-to-cortex distance; Mono., monophasic; PA, posterior-anterior; PA-AP, posterior-anterior to anterior-posterior; rMT, resting motor threshold; TMS, transcranial magnetic stimulation.

| **Aβ (N = 58; 472 obs)** | | **Sum Sq** | **Mean Sq** | **NumDF** | **DenDF** | **F value** | **p val.** | **pR2** |
|---|---|---|---|---|---|---|---|---|
| | Aβ risk group | 47.38434 | 47.38434 | 1 | 55.59652 | 2.109548 | 0.1520033 | 0.0128263 |
| | waveform type | 13360.57927 | 6680.28963 | 2 | 412.27788 | 297.406039 | < 0.0001 | 0.0942367 |
| | CCD | 244.24966 | 244.24966 | 1 | 463.995 | 10.873978 | 0.0010502 | 0.0260185 |
| | Aβ risk group:waveform type | 177.62403 | 88.81201 | 2 | 410.01049 | 3.953905 | 0.0199155 | 0.002405 |

| *post-hoc* | ***waveform type*** | ***estimate*** | ***SE*** | ***df*** | ***lower.CL*** | ***upper.CL*** | ***d*** | ***d lower.CL*** | ***d upper.CL*** |
|---|---|---|---|---|---|---|---|---|---|
| | Mono. PA | 6.696285 | 3.2766 | 65.84171 | 0.1540496 | 13.23852 | 0.5037209 | 0.01120613 | 0.9925297 |
| | Biph. AP-PA | 3.405155 | 3.186406 | 58.97351 | -2.970889 | 9.781199 | 0.2783154 | -0.2357516 | 0.7900494 |
| | Biph. PA-AP | 3.611828 | 3.187283 | 59.03723 | -2.765827 | 9.989482 | 0.294967 | -0.2191918 | 0.8066586 |

| **Tau181 (N = 49; 404 obs)** | | **Sum Sq** | **Mean Sq** | **NumDF** | **DenDF** | **F value** | **p val.** | **FDR p** | **pR2** | **β std.** |
|---|---|---|---|---|---|---|---|---|---|---|
| | %-tau181 | 110.19207 | 110.19207 | 1 | 45.30152 | 5.246575 | 0.026696 | 0.106784 | 0.0918906 | -3.5995 |
| | waveform type | 11591.46689 | 5795.73344 | 2 | 355.39556 | 275.952256 | < 0.0001 | | 0.1738899 | |
| | CCD | 279.22847 | 279.22847 | 1 | 393.92991 | 13.294905 | 0.0003018 | | 0.0390663 | 2.2894 |
| | BMI | 98.39373 | 98.39373 | 1 | 44.99909 | 4.684821 | 0.0357744 | | 0.0840214 | -3.4941 |

| **Tau217 (N = 55; 449 obs)** | | **Sum Sq** | **Mean Sq** | **NumDF** | **DenDF** | **F value** | **p val.** | **FDR p** |
|---|---|---|---|---|---|---|---|---|
| | %-tau217 | 9.461211 | 9.461211 | 1 | 51.37706 | 0.4279162 | 0.5159308 | 0.7738963 |
| | waveform type | 12666.490959 | 6333.24548 | 2 | 394.08767 | 286.4430748 | < 0.0001 | |
| | CCD | 268.639738 | 268.639738 | 1 | 442.2603 | 12.1501674 | 0.0005398 | |
| | BMI | 115.327833 | 115.327833 | 1 | 51.04716 | 5.2161027 | 0.0265711 | |

# Supplementary Table 3. Optimized linear models examining associations between corticospinal recruitment slope and Alzheimer's disease biomarkers in cognitively unimpaired older adults.

Linear model analyses with corticospinal recruitment slope as the dependent variable. Values were square-root transformed to meet the assumption of normally distributed residuals. Models examined the following primary predictors: A) Plasma Aβ42/Aβ40 risk status (high risk <0.10 vs. low risk ≥0.10), B) Plasma %-tau181 ratio, C) Plasma %-tau217 ratio. Tau models included the interaction between the primary predictor and Aβ risk group. Initial models included age, sex, APOE ε4 carrier status, BMI, HbA1c, HOMA-IR and resting heart rate as control predictors, with all continuous variables standardized. Models were optimized through backward elimination, retaining the main predictor regardless of significance. Results of the models are shown as Type III ANOVA with retained predictors after optimization. Post-hoc analyses examined biomarker effects within each Aβ risk group using estimated marginal means for categorical predictors. Post-hoc comparisons were treated as sensitivity analyses and are reported as estimates and Cohen's d, each with its 95% confidence interval, without p values. The tau models (B and C) were exploratory. For these models, the p values of the tau term and of its interaction with Aβ risk group are also reported after correction for multiple comparisons with the false discovery rate procedure (FDR p), applied separately to the %-tau181 terms (12 tests) and to the %-tau217 terms (15 tests) of the final models in Supplementary Tables 2 to 10. Effect size measures are estimated only for significant terms. Abbreviations: ANOVA, analysis of variance; APOE, apolipoprotein E; Aβ, amyloid-β; Aβ40, amyloid-β 40; Aβ42, amyloid-β 42; BMI, body mass index; CI, confidence interval; d, Cohen's d; Df, degrees of freedom; F value, F statistic; FDR p, p value corrected with the false discovery rate procedure; HbA1c, glycated hemoglobin; HOMA-IR, homeostatic model assessment of insulin resistance; lower.CL and upper.CL, lower and upper limits of the 95% confidence interval; Mean Sq, mean square; N, number of participants; p val., p value; R2, proportion of variance explained; SE, standard error; Sum Sq, sum of squares; %-tau181, ratio of phosphorylated to non-phosphorylated tau at threonine 181; %-tau217, ratio of phosphorylated to non-phosphorylated tau at threonine 217.

| | | Df | Sum Sq | Mean Sq | F value | p val. | R2 | | |
|---|---|---|---|---|---|---|---|---|---|
| **Aβ (N = 39)** | Aβ risk group | 1 | 0.0519219 | 0.0519219 | 4.496498 | 0.0407311 | 0.1083585 | | |
| | | | | | | | | | |
| *post-hoc* | ***contrast*** | ***estimate*** | ***SE*** | ***df*** | ***lower.CL*** | ***upper.CL*** | ***d*** | ***d lower.CL*** | ***d upper.CL*** |
| | Low Aβ risk - High Aβ risk | -0.0731917 | 0.0345163 | 37 | -0.1431284 | -0.00325497 | -0.6972144 | -1.35637 | -0.02918515 |
| | | | | | | | | | |
| **Tau181 (N = 37)** | | **Df** | **Sum Sq** | **Mean Sq** | **F value** | **p val.** | **FDR p** | | |
| | Aβ risk group | 1 | 0.05962831 | 0.05962831 | 4.856483 | 0.03441489 | | | |
| | %-tau181 | 1 | 0.0072581 | 0.0072581 | 0.5911431 | 0.4472857 | 0.8373373 | | |
| | | | | | | | | | |
| **Tau217 (N = 38)** | | **Df** | **Sum Sq** | **Mean Sq** | **F value** | **p val.** | **FDR p** | | |
| | %-tau217 | 1 | 0.0094449 | 0.0094449 | 0.7241802 | 0.4004012 | 0.6673354 | | |

# Supplementary Table 4. Optimized linear mixed models examining associations between short-interval intracortical inhibition (SICI) and Alzheimer's disease biomarkers in cognitively unimpaired older adults.

Linear mixed model analyses with log10-transformed SICI values (collected using monophasic PA pulses) as the dependent variable. Models examined the following primary predictors: A) Plasma Aβ42/Aβ40 risk status (high risk <0.10 vs. low risk ≥0.10), B) Plasma %-tau181 ratio, C) Plasma %-tau217 ratio. Initial models included age, sex, APOE ε4 carrier status, BMI, HbA1c, HOMA-IR and resting heart rate as control predictors, with all continuous variables standardized. Models were optimized through backward elimination, retaining the main predictor regardless of significance. Random intercepts were included for participants. Model results are shown as Type III ANOVA tables. Post-hoc analyses for significant interactions examined biomarker effects using simple slope analysis. The tau models (B and C) were exploratory. For these models, the p values of the tau term and of its interaction with Aβ risk group are also reported after correction for multiple comparisons with the false discovery rate procedure (FDR p), applied separately to the %-tau181 terms (12 tests) and to the %-tau217 terms (15 tests) of the final models in Supplementary Tables 2 to 10. Log10 transformation was applied to meet normality assumptions. Abbreviations: ANOVA, analysis of variance; AP-PA, anterior-posterior to posterior-anterior; APOE, apolipoprotein E; Aβ, amyloid-β; Aβ40, amyloid-β 40; Aβ42, amyloid-β 42; BMI, body mass index; d, Cohen's d; DenDF, denominator degrees of freedom; df, degrees of freedom; F value, F statistic; FDR p, p value corrected with the false discovery rate procedure; HbA1c, glycated hemoglobin; HOMA-IR, homeostatic model assessment of insulin resistance; Mean Sq, mean square; N, number of participants; NumDF, numerator degrees of freedom; obs, observations; pR2, partial $R^2$, the proportion of variance explained by a given term; p val., p value; SE, standard error; Sum Sq, sum of squares; t.ratio, t statistic; %-tau181, ratio of phosphorylated to non-phosphorylated tau at threonine 181; %-tau217, ratio of phosphorylated to non-phosphorylated tau at threonine 217; β std., standardized beta estimate; MEP, motor evoked potential; PA, posterior-anterior; SICI, short-interval intracortical inhibition.

| **Aβ (N = 47; 76 obs)** | | **Sum Sq** | **Mean Sq** | **NumDF** | **DenDF** | **F value** | **p val.** |
|---|---|---|---|---|---|---|---|
| | Aβ risk group | 0.0062401 | 0.0062401 | 1 | 44.17164 | 0.4549852 | 0.5034923 |

| **Tau181 (N = 41; 67 obs)** | | **Sum Sq** | **Mean Sq** | **NumDF** | **DenDF** | **F value** | **p val.** | **FDR p** |
|---|---|---|---|---|---|---|---|---|
| | %-tau181 | 0.0014859 | 0.0014859 | 1 | 37.80232 | 0.109732 | 0.7422788 | 0.8530875 |

| **Tau217 (N = 46; 75 obs)** | | **Sum Sq** | **Mean Sq** | **NumDF** | **DenDF** | **F value** | **p val.** | **FDR p** |
|---|---|---|---|---|---|---|---|---|
| | %-tau217 | 0.0040562 | 0.0040562 | 1 | 43.49435 | 0.2954024 | 0.5895543 | 0.8039376 |

# Supplementary Table 5. Optimized linear mixed models examining associations between long-interval intracortical inhibition (LICI) and Alzheimer's disease biomarkers in cognitively unimpaired older adults.

Linear mixed model analyses with log10-transformed LICI values (collected using monophasic PA pulses) as the dependent variable. Models examined the following primary predictors: A) Plasma Aβ42/Aβ40 risk status (high risk <0.10 vs. low risk ≥0.10), B) Plasma %-tau181 ratio, C) Plasma %-tau217 ratio. Initial models included age, sex, APOE ε4 carrier status, BMI, HbA1c, HOMA-IR and resting heart rate as control predictors, with all continuous variables standardized. Models were optimized through backward elimination, retaining the main predictor regardless of significance. Random intercepts were included for participants. Model results are shown as Type III ANOVA tables. Post-hoc analyses for significant interactions examined biomarker effects using simple slope analysis. Post-hoc comparisons were treated as sensitivity analyses and are reported as estimates and Cohen's d, each with its 95% confidence interval, without p values. The tau models (B and C) were exploratory. For these models, the p values of the tau term and of its interaction with Aβ risk group are also reported after correction for multiple comparisons with the false discovery rate procedure (FDR p), applied separately to the %-tau181 terms (12 tests) and to the %-tau217 terms (15 tests) of the final models in Supplementary Tables 2 to 10. Log10 transformation was applied to meet normality assumptions. Abbreviations: ANOVA, analysis of variance; AP-PA, anterior-posterior to posterior-anterior; APOE, apolipoprotein E; Aβ, amyloid-β; Aβ40, amyloid-β 40; Aβ42, amyloid-β 42; BMI, body mass index; CI, confidence interval; d, Cohen's d; DenDF, denominator degrees of freedom; df, degrees of freedom; F value, F statistic; FDR p, p value corrected with the false discovery rate procedure; HbA1c, glycated hemoglobin; HOMA-IR, homeostatic model assessment of insulin resistance; lower.CL and upper.CL, lower and upper limits of the 95% confidence interval; Mean Sq, mean square; N, number of participants; NumDF, numerator degrees of freedom; obs, observations; pR2, partial $R^2$, the proportion of variance explained by a given term; p val., p value; SE, standard error; Sum Sq, sum of squares; %-tau181, ratio of phosphorylated to non-phosphorylated tau at threonine 181; %-tau217, ratio of phosphorylated to non-phosphorylated tau at threonine 217; β std., standardized beta estimate; LICI, long-interval intracortical inhibition; MEP, motor evoked potential; PA, posterior-anterior.

| **Aβ (N = 47; 76 obs)** | | **Sum Sq** | **Mean Sq** | **NumDF** | **DenDF** | **F value** | **p val.** | | |
|---|---|---|---|---|---|---|---|---|---|
| | Aβ risk group | 0.0015195 | 0.0015195 | 1 | 43.31937 | 0.023329 | 0.8793138 | | |
| **Tau181 (N = 41; 67 obs)** | | **Sum Sq** | **Mean Sq** | **NumDF** | **DenDF** | **F value** | **p val.** | **FDR p** | |
| | %-tau181 | 0.0198162 | 0.0198162 | 1 | 34.80401 | 0.285802 | 0.5963224 | 0.8373373 | |
| **Tau217 (N = 46; 75 obs)** | | **Sum Sq** | **Mean Sq** | **NumDF** | **DenDF** | **F value** | **p val.** | **FDR p** | **pR2** |
| | Aβ risk group | 0.1833585 | 0.1833585 | 1 | 37.26311 | 2.792868 | 0.1030637 | | 0.0555395 |
| | %-tau217 | 0.1621251 | 0.1621251 | 1 | 38.39449 | 2.469446 | 0.1242844 | 0.3728533 | 0.0808644 |
| | Aβ risk group:%-tau217 | 0.3587751 | 0.3587751 | 1 | 38.39449 | 5.464766 | 0.0247133 | 0.1615268 | 0.0995466 |
| *posthoc* | ***contrast*** | ***estimate*** | ***SE*** | ***df*** | ***lower.CL*** | ***upper.CL*** | ***d*** | ***d lower.CL*** | ***d upper.CL*** |
| | Low Aβ risk | -0.2089 | 0.1002 | 40.1771 | -0.4114 | -0.0064 | -0.6578 | -1.2887 | -0.0191 |
| | High Aβ risk | 0.0409 | 0.0376 | 39.2823 | -0.035 | 0.1169 | 0.3478 | -0.2845 | 0.9757 |

# Supplementary Table 6. Optimized linear mixed models examining associations between intracortical facilitation (ICF) and Alzheimer's disease biomarkers in cognitively unimpaired older adults.

Linear mixed model analyses with log10-transformed ICF values (collected using monophasic PA pulses) as the dependent variable. Models examined the following primary predictors: A) Plasma Aβ42/Aβ40 risk status (high risk <0.10 vs. low risk ≥0.10), B) Plasma %-tau181 ratio, C) Plasma %-tau217 ratio. Initial models included age, sex, APOE ε4 carrier status, BMI, HbA1c, HOMA-IR and resting heart rate as control predictors, with all continuous variables standardized. Models were optimized through backward elimination, retaining the main predictor regardless of significance. Random intercepts were included for participants. Model results are shown as Type III ANOVA tables. Post-hoc analyses for significant interactions examined biomarker effects using simple slope analysis. Post-hoc comparisons were treated as sensitivity analyses and are reported as estimates and Cohen's d, each with its 95% confidence interval, without p values. The tau models (B and C) were exploratory. For these models, the p values of the tau term and of its interaction with Aβ risk group are also reported after correction for multiple comparisons with the false discovery rate procedure (FDR p), applied separately to the %-tau181 terms (12 tests) and to the %-tau217 terms (15 tests) of the final models in Supplementary Tables 2 to 10. Log10 transformation was applied to meet normality assumptions. Abbreviations: ANOVA, analysis of variance; AP-PA, anterior-posterior to posterior-anterior; APOE, apolipoprotein E; Aβ, amyloid-β; Aβ40, amyloid-β 40; Aβ42, amyloid-β 42; BMI, body mass index; CI, confidence interval; d, Cohen's d; DenDF, denominator degrees of freedom; df, degrees of freedom; F value, F statistic; FDR p, p value corrected with the false discovery rate procedure; lower.CL and upper.CL, lower and upper limits of the 95% confidence interval; Mean Sq, mean square; N, number of participants; NumDF, numerator degrees of freedom; obs, observations; pR2, partial $R^2$, the proportion of variance explained by a given term; p val., p value; SE, standard error; Sum Sq, sum of squares; %-tau181, ratio of phosphorylated to non-phosphorylated tau at threonine 181; %-tau217, ratio of phosphorylated to non-phosphorylated tau at threonine 217; β std., standardized beta estimate; HbA1c, glycated hemoglobin; HOMA-IR, homeostatic model assessment of insulin resistance; ICF, intracortical facilitation; MEP, motor evoked potential; PA, posterior-anterior.

| **Aβ (N = 47; 76 obs)** | | **Sum Sq** | **Mean Sq** | **NumDF** | **DenDF** | **F value** | **p val.** |
|---|---|---|---|---|---|---|---|
| | Aβ risk group | 0.0031935 | 0.0031935 | 1 | 39.13045 | 0.1418737 | 0.7084602 |
| | BMI | 0.2142103 | 0.1071052 | 2 | 41.18407 | 4.7581812 | 0.0138325 |
| | HOMA-IR | 0.2790103 | 0.2790103 | 1 | 32.74933 | 12.395121 | 0.0012898 |

| **Tau181 (N = 41; 67 obs)** | | **Sum Sq** | **Mean Sq** | **NumDF** | **DenDF** | **F value** | **p val.** | **FDR p** |
|---|---|---|---|---|---|---|---|---|
| | %-tau181 | 0.0143006 | 0.0143006 | 1 | 27.72271 | 0.572787 | 0.4555379 | 0.8373373 |
| | APOE ε4 carrier status | 0.2584749 | 0.1292374 | 2 | 33.90522 | 5.176393 | 0.0109183 | |
| | HOMA-IR | 0.3685122 | 0.3685122 | 1 | 23.67051 | 14.760149 | 0.0007999 | |

| **Tau217 (N = 46; 75 obs)** | | **Sum Sq** | **Mean Sq** | **NumDF** | **DenDF** | **F value** | **p val.** | **FDR p** | **pR2** |
|---|---|---|---|---|---|---|---|---|---|
| | Aβ risk group | 0.0952388 | 0.0952388 | 1 | 26.80897 | 3.858703 | 0.0599334 | | 0.0640376 |
| | %-tau217 | 0.000176 | 0.000176 | 1 | 27.86632 | 0.007129 | 0.9333154 | 0.9333154 | 0.0251302 |
| | BMI | 0.1932532 | 0.1932532 | 1 | 24.84124 | 7.829862 | 0.0097847 | | 0.1231393 |
| | HOMA-IR | 0.0987601 | 0.0987601 | 1 | 22.55843 | 4.001373 | 0.0576422 | | 0.0703661 |
| | Aβ risk group:%-tau217 | 0.1109579 | 0.1109579 | 1 | 27.70608 | 4.495578 | 0.0430738 | 0.1615268 | 0.0729032 |

| *posthoc* | ***contrast*** | ***estimate*** | ***SE*** | ***df*** | ***lower.CL*** | ***upper.CL*** | ***d*** | ***d lower.CL*** | ***d upper.CL*** |
|---|---|---|---|---|---|---|---|---|---|
| | Low Aβ risk | 0.0509 | 0.0421 | 35.1978 | -0.0345 | 0.1364 | 0.4077 | -0.2626 | 1.0724 |
| | High Aβ risk | -0.0472 | 0.017 | 34.5391 | -0.0817 | -0.0127 | -0.9457 | -1.6426 | -0.2365 |

**Supplementary Table 7. Linear models examining associations between I/O curve inflection point and Alzheimer's disease biomarkers in cognitively unimpaired older adults.**

Linear model analyses with I/O curve inflection point (stimulation intensity at half-maximal MEP response) as the dependent variable, using both raw stimulation intensity (% MSO) and rMT-corrected intensity (multiples of rMT). Models examined the following primary predictors: A) Plasma Aβ42/Aβ40 risk status (high risk <0.10 vs. low risk ≥0.10), B) Plasma %-tau181 ratio, C) Plasma %-tau217 ratio. Tau models included the interaction between the primary predictor and Aβ risk group. Initial models included age, sex, APOE ε4 carrier status, BMI, HbA1c, HOMA-IR, resting heart rate and biphasic AP-PA rMT as control predictors, with continuous variables standardized. For rMT-corrected models, biphasic AP-PA rMT was not included as a covariate, as the dependent variable was already normalized to rMT. CCD was not included as a covariate in any model. Models were optimized through backward elimination, retaining the main predictor regardless of significance. Results are shown as Type III ANOVA with retained predictors. Post-hoc simple slope analyses examined biomarker effects within each Aβ risk group for significant interactions. Post-hoc comparisons were treated as sensitivity analyses and are reported as estimates and Cohen's d, each with its 95% confidence interval, without p values. The tau models (B and C) were exploratory. For these models, the p values of the tau term and of its interaction with Aβ risk group are also reported after correction for multiple comparisons with the false discovery rate procedure (FDR p), applied separately to the %-tau181 terms (12 tests) and to the %-tau217 terms (15 tests) of the final models in Supplementary Tables 2 to 10. Effect size measures ($R^2$ and Cohen's d) are reported for significant terms. Abbreviations: ANOVA, analysis of variance; AP-PA, anterior-posterior to posterior-anterior; APOE, apolipoprotein E; Aβ, amyloid-β; Aβ40, amyloid-β 40; Aβ42, amyloid-β 42; BMI, body mass index; CCD, coil-to-cortex distance; CI, confidence interval; d, Cohen's d; Df, degrees of freedom; F value, F statistic; FDR p, p value corrected with the false discovery rate procedure; HbA1c, glycated hemoglobin; HOMA-IR, homeostatic model assessment of insulin resistance; I/O, input/output; lower.CL and upper.CL, lower and upper limits of the 95% confidence interval; Mean Sq, mean square; MEP, motor evoked potential; MSO, maximum stimulator output; N, number of participants; p val., p value; rMT, resting motor threshold; Rsq and $R^2$, proportion of variance explained; SE, standard error; Sum Sq, sum of squares; %-tau181, ratio of phosphorylated to non-phosphorylated tau at threonine 181; %-tau217, ratio of phosphorylated to non-phosphorylated tau at threonine 217; β std., standardized beta estimate.

| | | | | | | | | | | |
|---|---|---|---|---|---|---|---|---|---|---|
| **Raw I/O curve** | **Aβ (N = 43)** | | **Df** | **Sum Sq** | **Mean Sq** | **F value** | **p val.** | | | |
| | | Aβ risk group | 1 | 18.51244 | 18.51244 | 0.3981641 | 0.5317198 | | | |
| | | BMI | 1 | 347.4432 | 347.4432 | 7.472782 | 0.009369005 | | | |
| | | rMT biphasic AP-PA | 1 | 1239.95567 | 1239.95567 | 26.6688727 | 0.0000075 | | | |
| | **Tau181 (N = 37)** | | **Df** | **Sum Sq** | **Mean Sq** | **F value** | **p val.** | **FDR p** | | |
| | | %-tau181 | 1 | 16.64802 | 16.64802 | 0.392611 | 0.535241 | 0.8373373 | | |
| | | BMI | 1 | 194.5961 | 194.5961 | 4.58917 | 0.03964578 | | | |
| | | rMT biphasic AP-PA | 1 | 874.0435 | 874.0435 | 20.61261 | 0.00007103271 | | | |
| | **Tau217 (N = 41)** | | **Df** | **Sum Sq** | **Mean Sq** | **F value** | **p val.** | **FDR p** | **Rsq** | |
| | | Aβ risk group | 1 | 35.24189 | 35.24189 | 0.8708825 | 0.3571047 | | 0.0242783 | |
| | | %-tau217 | 1 | 34.43124 | 34.43124 | 0.8508501 | 0.3626273 | 0.6673354 | 0.073354 | |
| | | BMI | 1 | 248.4611 | 248.4611 | 6.139866 | 0.0181886 | | 0.1492437 | |
| | | rMT biphasic AP-PA | 1 | 1135.274 | 1135.274 | 28.05441 | 0.000006534351 | | 0.4449239 | |
| | | Aβ risk group:%-tau217 | 1 | 179.705478 | 179.705478 | 4.4408052 | 0.0423252 | 0.1615268 | 0.1125942 | |
| | *post-hoc* | ***contrast*** | ***estimate*** | ***SE*** | ***df*** | ***lower.CL*** | ***upper.CL*** | ***d*** | ***d lower.CL*** | ***d upper.CL*** |
| | | Low Aβ risk | -2.394 | 1.4383 | 35 | -5.3139 | 0.5258 | -0.5627 | -1.2343 | 0.1166 |
| | | High Aβ risk | 0.8867 | 0.6917 | 35 | -0.5174 | 2.2908 | 0.4334 | -0.2399 | 1.1006 |
| **rMT-corrected I/O curve** | | | | | | | | | | |
| | **Aβ (N = 45)** | | **Df** | **Sum Sq** | **Mean Sq** | **F value** | **p val.** | | | |
| | | Aβ risk group | 1 | 0.0206897 | 0.0206897 | 0.7837278 | 0.3809274 | | | |
| | **Tau181 (N = 39)** | | **Df** | **Sum Sq** | **Mean Sq** | **F value** | **p val.** | **FDR p** | **Rsq** | **β std.** |
| | | %-tau181 | 1 | 0.1561723 | 0.1561723 | 7.072383 | 0.0115005 | 0.06900325 | 0.160472 | 0.01301 |
| | **Tau217 (N = 42)** | | **Df** | **Sum Sq** | **Mean Sq** | **F value** | **p val.** | **FDR p** | **Rsq** | **β std.** |
| | | %-tau217 | 1 | 0.1238483 | 0.1238483 | 5.533914 | 0.0236593 | 0.1615268 | 0.1215339 | 0.02603 |

# Supplementary Table 8. Linear models examining associations between I/O curve maximum slope and Alzheimer's disease biomarkers in cognitively unimpaired older adults.

Linear model analyses with I/O curve maximum slope as the dependent variable, using both raw stimulation intensity (% MSO) and rMT-corrected intensity (multiples of rMT). Models examined the following primary predictors: A) Plasma Aβ42/Aβ40 risk status (high risk <0.10 vs. low risk ≥0.10), B) Plasma %-tau181 ratio, C) Plasma %-tau217 ratio. Tau models included the interaction between the primary predictor and Aβ risk group. Initial models included age, sex, APOE ε4 carrier status, BMI, HbA1c, HOMA-IR, resting heart rate and biphasic AP-PA rMT as control predictors, with continuous variables standardized. For rMT-corrected models, biphasic AP-PA rMT was not included as a covariate, as the dependent variable was already normalized to rMT. CCD was not included as a covariate in any model. Models were optimized through backward elimination, retaining the main predictor regardless of significance. Results are shown as Type III ANOVA with retained predictors. Post-hoc analyses were not performed as no significant interactions emerged. The tau models (B and C) were exploratory. For these models, the p values of the tau term and of its interaction with Aβ risk group are also reported after correction for multiple comparisons with the false discovery rate procedure (FDR p), applied separately to the %-tau181 terms (12 tests) and to the %-tau217 terms (15 tests) of the final models in Supplementary Tables 2 to 10. Effect sizes ($R^2$ and standardized β) are reported for significant primary predictor effects. Abbreviations: ANOVA, analysis of variance; AP-PA, anterior-posterior to posterior-anterior; APOE, apolipoprotein E; Aβ, amyloid-β; Aβ40, amyloid-β 40; Aβ42, amyloid-β 42; BMI, body mass index; CCD, coil-to-cortex distance; d, Cohen's d; Df, degrees of freedom; F value, F statistic; FDR p, p value corrected with the false discovery rate procedure; HbA1c, glycated hemoglobin; HOMA-IR, homeostatic model assessment of insulin resistance; I/O, input/output; Mean Sq, mean square; MEP, motor evoked potential; MSO, maximum stimulator output; N, number of participants; p val., p value; rMT, resting motor threshold; Rsq and $R^2$, proportion of variance explained; SE, standard error; Sum Sq, sum of squares; t.ratio, t statistic; %-tau181, ratio of phosphorylated to non-phosphorylated tau at threonine 181; %-tau217, ratio of phosphorylated to non-phosphorylated tau at threonine 217; β std., standardized beta estimate.

| | | | | | | | | |
|---|---|---|---|---|---|---|---|---|
| **Raw I/O curve** | | | | | | | | |
| | **Aβ (N = 42)** | | **Df** | **Sum Sq** | **Mean Sq** | **F value** | **p val.** | |
| | | Aβ risk group | 1 | 2718.785 | 2718.785 | 0.2720235 | 0.6050044 | |
| | | HOMA-IR | 1 | 71372.01 | 71372.01 | 7.141009 | 0.01103611 | |
| | | rMT biphasic AP-PA | 1 | 127682 | 127681.997 | 12.775011 | 0.000976 | |
| | **Tau181 (N = 37)** | | **Df** | **Sum Sq** | **Mean Sq** | **F value** | **p val.** | **FDR p** |
| | | %-tau181 | 1 | 841.4199 | 841.4199 | 0.07783293 | 0.7819969 | 0.8530875 |
| | | HOMA-IR | 1 | 78749.22 | 78749.22 | 7.284452 | 0.01088003 | |
| | | rMT biphasic AP-PA | 1 | 115408.86 | 115408.86 | 10.675538 | 0.0025373 | |
| | **Tau217 (N = 40)** | | **Df** | **Sum Sq** | **Mean Sq** | **F value** | **p val.** | **FDR p** |
| | | %-tau217 | 1 | 2041.094 | 2041.094 | 0.1938879 | 0.6623329 | 0.8279161 |
| | | HOMA-IR | 1 | 79811.65 | 79811.65 | 7.581483 | 0.009183854 | |
| | | rMT biphasic AP-PA | 1 | 118629.591 | 118629.591 | 11.268884 | 0.0018711 | |
| **rMT-corrected I/O curve** | **Aβ (N = 42)** | | **Df** | **Sum Sq** | **Mean Sq** | **F value** | **p val.** | |
| | | Aβ risk group | 1 | 51202322 | 51202322 | 1.300239 | 0.2609513 | |
| | **Tau181 (N = 37)** | | **Df** | **Sum Sq** | **Mean Sq** | **F value** | **p val.** | **FDR p** |
| | | %-tau181 | 1 | 10434111 | 10434111 | 0.2389663 | 0.628003 | 0.8373373 |
| | **Tau217 (N = 40)** | | **Df** | **Sum Sq** | **Mean Sq** | **F value** | **p val.** | **FDR p** |
| | | %-tau217 | 1 | 1856475 | 1856475 | 0.0445252 | 0.8340071 | 0.9268513 |

# Supplementary Table 9. Linear models examining associations between I/O curve upper asymptote and Alzheimer's disease biomarkers in cognitively unimpaired older adults.

Linear model analyses with I/O curve upper asymptote as the dependent variable, using both raw stimulation intensity (% MSO) and rMT-corrected intensity (multiples of rMT). Models examined the following primary predictors: A) Plasma Aβ42/Aβ40 risk status (high risk <0.10 vs. low risk ≥0.10), B) Plasma %-tau181 ratio, C) Plasma %-tau217 ratio. Tau models included the interaction between the primary predictor and Aβ risk group. Initial models included age, sex, APOE ε4 carrier status, BMI, HbA1c, HOMA-IR, resting heart rate and biphasic AP-PA rMT as control predictors, with continuous variables standardized. For rMT-corrected models, biphasic AP-PA rMT was not included as a covariate, as the dependent variable was already normalized to rMT. CCD was not included as a covariate in any model. Models were optimized through backward elimination, retaining the main predictor regardless of significance. Results are shown as Type III ANOVA with retained predictors. Post-hoc analyses examined biomarker effects within Aβ risk groups using estimated marginal means (for Aβ risk status). Post-hoc comparisons were treated as sensitivity analyses and are reported as estimates and Cohen's d, each with its 95% confidence interval, without p values. The tau models (B and C) were exploratory. For these models, the p values of the tau term and of its interaction with Aβ risk group are also reported after correction for multiple comparisons with the false discovery rate procedure (FDR p), applied separately to the %-tau181 terms (12 tests) and to the %-tau217 terms (15 tests) of the final models in Supplementary Tables 2 to 10. Effect size measures ($R^2$, standardized beta estimates and Cohen's d) are reported for significant terms. Abbreviations: ANOVA, analysis of variance; AP-PA, anterior-posterior to posterior-anterior; APOE, apolipoprotein E; Aβ, amyloid-β; Aβ40, amyloid-β 40; Aβ42, amyloid-β 42; BMI, body mass index; CCD, coil-to-cortex distance; CI, confidence interval; d, Cohen's d; Df, degrees of freedom; F value, F statistic; FDR p, p value corrected with the false discovery rate procedure; HbA1c, glycated hemoglobin; HOMA-IR, homeostatic model assessment of insulin resistance; I/O, input/output; lower.CL and upper.CL, lower and upper limits of the 95% confidence interval; Mean Sq, mean square; MEP, motor evoked potential; MSO, maximum stimulator output; N, number of participants; p val., p value; rMT, resting motor threshold; Rsq and $R^2$, proportion of variance explained; SE, standard error; Sum Sq, sum of squares; %-tau181, ratio of phosphorylated to non-phosphorylated tau at threonine 181; %-tau217, ratio of phosphorylated to non-phosphorylated tau at threonine 217; β std., standardized beta estimate.

| | | | | | | | | | | |
|---|---|---|---|---|---|---|---|---|---|---|
| **Raw I/O curve** | **Aβ (N = 43)** | | **Df** | **Sum Sq** | **Mean Sq** | **F value** | **p val.** | **Rsq** | | |
| | | Aβ risk group | 1 | 7519115 | 7519115 | 2.5213 | 0.1201923 | 0.059295 | | |
| | | rMT biphasic AP-PA | 1 | 46579075 | 46579075 | 15.61884 | 0.0003071 | 0.2808192 | | |
| | *post-hoc* | **contrast** | **estimate** | **SE** | **df** | **lower.CL** | **upper.CL** | **d** | **d lower.CL** | **d upper.CL** |
| | | Low Aβ risk - High Aβ risk | -855.7671 | 538.9436 | 40 | -1945.013 | 233.4786 | -0.5021255 | -1.128514 | 0.1303365 |
| | **Tau181 (N = 38)** | | **Df** | **Sum Sq** | **Mean Sq** | **F value** | **p val.** | **FDR p** | **Rsq** | **β std.** |
| | | %-tau181 | 1 | 11462230 | 11462230 | 3.852239 | 0.05766706 | 0.1730012 | 0.099151 | 588.7 |
| | | rMT biphasic AP-PA | 1 | 36615707 | 36615707 | 12.30584 | 0.0012607 | | 0.2601337 | -1006 |
| | **Tau217 (N = 41)** | | **Df** | **Sum Sq** | **Mean Sq** | **F value** | **p val.** | **FDR p** | | |
| | | %-tau217 | 1 | 96774.08 | 96774.08 | 0.02927161 | 0.8650612 | 0.9268513 | | |
| | | rMT biphasic AP-PA | 1 | 50375198 | 50375198 | 15.2371676 | 0.0003756 | | | |
| **rMT-corrected I/O curve** | **Aβ (N = 44)** | | **Df** | **Sum Sq** | **Mean Sq** | **F value** | **p val.** | | | |
| | | Aβ risk group | 1 | 13971759 | 13971759 | 3.33539 | 0.0749183 | | | |
| | **Tau181 (N = 39)** | | **Df** | **Sum Sq** | **Mean Sq** | **F value** | **p val.** | **FDR p** | **Rsq** | **β std.** |
| | | %-tau181 | 1 | 36555154 | 36555154 | 9.42931 | 0.0039888 | 0.04786584 | 0.2030896 | 980.8 |
| | **Tau217 (N = 42)** | | **Df** | **Sum Sq** | **Mean Sq** | **F value** | **p val.** | **FDR p** | | |
| | | %-tau217 | 1 | 3997973 | 3997973 | 0.8816553 | 0.3533843 | 0.6673354 | | |

**Supplementary Table 10. Linear mixed models examining associations between the rMT-normalized I/O curve and Alzheimer's disease biomarkers in cognitively unimpaired older adults.**

Linear mixed model analyses with log10-transformed MEP amplitude as the dependent variable. Stimulation intensity values (%MSO) were normalized to rMT (%MSO/rMT) and binned into six categorical levels (<0.9, 0.9 to 1.05, 1.05 to 1.2, 1.2 to 1.35, 1.35 to 1.5, ≥1.5 %MSO/rMT), creating a within-subject repeated-measures factor. Models examined the following primary predictors: A) Plasma Aβ42/Aβ40 risk status (high risk <0.10 vs. low risk ≥0.10), B) Plasma %-tau181 ratio, C) Plasma %-tau217 ratio. Each model included the interaction between the primary predictor and %MSO/rMT bin, as well as the interaction between Aβ risk status and %MSO/rMT bin. Initial models included age, sex, APOE ε4 carrier status, and BMI as control predictors, with continuous variables standardized. Random intercepts were included for participants. Models were optimized through backward elimination, retaining main predictors. Results are shown as Type III ANOVA. Post-hoc analyses examined Aβ risk status effects within intensity bins using estimated marginal means. Post-hoc comparisons were treated as sensitivity analyses and are reported as estimates and Cohen's d, each with its 95% confidence interval, without p values. The tau models (B and C) were exploratory. For these models, the p values of the tau term and of its interaction with Aβ risk group are also reported after correction for multiple comparisons with the false discovery rate procedure (FDR p), applied separately to the %-tau181 terms (12 tests) and to the %-tau217 terms (15 tests) of the final models in Supplementary Tables 2 to 10. Abbreviations: ANOVA, analysis of variance; AP-PA, anterior-posterior to posterior-anterior; APOE, apolipoprotein E; Aβ, amyloid-β; Aβ40, amyloid-β 40; Aβ42, amyloid-β 42; BMI, body mass index; CI, confidence interval; d, Cohen's d; DenDF, denominator degrees of freedom; df, degrees of freedom; F value, F statistic; FDR p, p value corrected with the false discovery rate procedure; lower.CL and upper.CL, lower and upper limits of the 95% confidence interval; Mean Sq, mean square; N, number of participants; NumDF, numerator degrees of freedom; obs, observations; pR2, partial $R^2$, the proportion of variance explained by a given term; p val., p value; SE, standard error; Sum Sq, sum of squares; %-tau181, ratio of phosphorylated to non-phosphorylated tau at threonine 181; %-tau217, ratio of phosphorylated to non-phosphorylated tau at threonine 217; β std., standardized beta estimate; I/O, input/output; MEP, motor evoked potential; MSO, maximum stimulator output; norm., normalized; rMT, resting motor threshold; Rsq, proportion of variance explained.

| **Aβ (N = 47; 241 obs)** | | **Sum Sq** | **Mean Sq** | **NumDF** | **DenDF** | **F value** | **p val.** | **Rsq** | | |
|---|---|---|---|---|---|---|---|---|---|---|
| | I/O rMT norm. bin | 72.026408 | 14.4052816 | 5 | 187.4932 | 341.4881588 | < 0.0001 | 0.7197412 | | |
| | Aβ risk group | 0.008602 | 0.008602 | 1 | 45.33402 | 0.2039174 | 0.6537303 | 0 | | |
| | I/O rMT norm. bin:Aβ risk group | 0.502533 | 0.1005066 | 5 | 187.4932 | 2.3825854 | 0.0400457 | 0.0321571 | | |
| *post-hoc* | ***contrast*** | ***I/O rMT norm. bin*** | ***estimate*** | ***SE*** | ***df*** | ***lower.CL*** | ***upper.CL*** | ***d*** | ***d lower.CL*** | ***d upper.CL*** |
| | Low Aβ risk - High Aβ risk | rMT-norm. I/O Bin: < 0.9 | -0.0001491 | 0.0752098 | 149.6007 | -0.1487598 | 0.1484616 | -0.0003241354 | -0.3208112 | 0.320164 |
| | Low Aβ risk - High Aβ risk | rMT-norm. I/O Bin: 0.9 to 1.05 | -0.0055071 | 0.0793178 | 165.6068 | -0.1621116 | 0.1510975 | -0.0107905 | -0.3153828 | 0.2938343 |
| | Low Aβ risk - High Aβ risk | rMT-norm. I/O Bin: 1.05 to 1.2 | 0.0918382 | 0.0768173 | 156.1449 | -0.05989692 | 0.2435733 | 0.1913509 | -0.1233696 | 0.5054617 |
| | Low Aβ risk - High Aβ risk | rMT-norm. I/O Bin: 1.2 to 1.35 | 0.1956503 | 0.0787413 | 163.5783 | 0.04017002 | 0.3511306 | 0.3885486 | 0.07860244 | 0.6973289 |
| | Low Aβ risk - High Aβ risk | rMT-norm. I/O Bin: 1.35 to 1.5 | -0.0348028 | 0.0842514 | 181.4566 | -0.2010412 | 0.1314357 | -0.06133102 | -0.3523141 | 0.2298208 |
| | Low Aβ risk - High Aβ risk | rMT-norm. I/O Bin: >= 1.5 | -0.1045187 | 0.088222 | 192.6555 | -0.2785238 | 0.0694864 | -0.1707089 | -0.4534163 | 0.1124397 |
| **Tau181 (N = 41; 210 obs)** | | **Sum Sq** | **Mean Sq** | **NumDF** | **DenDF** | **F value** | **p val.** | **FDR p** | | |
| | I/O rMT norm. bin | 65.2388194 | 13.0477639 | 5 | 161.50433 | 322.0215971 | < 0.0001 | | | |
| | Aβ risk group | 0.001864 | 0.001864 | 1 | 37.32458 | 0.0460044 | 0.8313353 | | | |
| | %-tau181 | 0.0000001 | 0.0000001 | 1 | 37.7491 | 0.0000032 | 0.9985924 | 0.9985924 | | |
| | I/O rMT norm. bin:Aβ risk group | 0.5154724 | 0.1030945 | 5 | 161.64544 | 2.5443937 | 0.0301904 | | | |
| **Tau217 (N = 44; 226 obs)** | | **Sum Sq** | **Mean Sq** | **NumDF** | **DenDF** | **F value** | **p val.** | **FDR p** | | |
| | I/O rMT norm. bin | 68.7494926 | 13.7498985 | 5 | 174.94678 | 338.8390935 | < 0.0001 | | | |
| | Aβ risk group | 0.0007333 | 0.0007333 | 1 | 41.4849 | 0.0180715 | 0.8937125 | | | |
| | %-tau217 | 0.0773238 | 0.0773238 | 1 | 40.62361 | 1.9054928 | 0.1750138 | 0.4375345 | | |
| | I/O rMT norm. bin:Aβ risk group | 0.6397205 | 0.1279441 | 5 | 174.90155 | 3.1529295 | 0.0094537 | | | |

**Supplementary Table 11. Between-session reliability of resting motor threshold and its variability in the two Aβ risk groups.**

rMT measured with the same procedure on separate days (up to six visits across the two studies), in participants with at least two sessions for a waveform. Upper part: intraclass correlation coefficient (ICC) from a random intercept model (95% CI from a parametric bootstrap, 1000 resamples); ICC adjusted for visit order (chronological visit number as a fixed effect); within-study ICC, in which each participant-by-study combination is a separate cluster, so that the 14 participants in both studies are compared only with sessions from the same study; standard error of measurement (SEM, within-participant SD); smallest detectable change ($SDC95 = 1.96 \times \sqrt{2} \times SEM$); mean within-participant coefficient of variation (CV); and change in rMT per visit (fixed effect of visit order). Lower part: variability in the two Aβ risk groups, tested with the Wilcoxon rank-sum test on each participant's SD across sessions and with a likelihood-ratio test (LRT) comparing a mixed model with one residual variance against a model with a separate residual variance for each group. Individual rMT values across visits are shown in Supplementary Figure 3. Abbreviations: AP-PA, anterior-posterior to posterior-anterior; Aβ, amyloid-β; Biph., biphasic; CI, confidence interval; CV, coefficient of variation; ICC, intraclass correlation coefficient; IQR, interquartile range; LRT, likelihood-ratio test; Mono., monophasic; MSO, maximum stimulator output; N, number of participants; PA, posterior-anterior; PA-AP, posterior-anterior to anterior-posterior; rMT, resting motor threshold; SD, standard deviation; SDC95, smallest detectable change at 95% confidence; SE, standard error; SEM, standard error of measurement.

| Reliability | waveform type | N | obs | Sessions per participant | Mean rMT (SD), %MSO | ICC [95% CI] | ICC adjusted for visit order | Within-study ICC [95% CI] | SEM (%MSO) | SDC95 (%MSO) | CV (%) | Change per visit, %MSO (SE), p |
|---|---|---|---|---|---|---|---|---|---|---|---|---|
| | Mono. PA | 24 | 59 | 2 to 3 | 72.7 (13.8) | 0.92 [0.83, 0.96] | 0.92 | 0.95 [0.89, 0.98] | 4.06 | 11.24 | 4.5 | 0.24 (SE 0.40), p = 0.557 |
| | Biph. AP-PA | 59 | 196 | 2 to 6 | 64.2 (11.8) | 0.87 [0.81, 0.91] | 0.87 | 0.87 [0.81, 0.91] | 4.38 | 12.15 | 5.4 | -0.06 (SE 0.25), p = 0.796 |
| | Biph. PA-AP | 58 | 194 | 2 to 6 | 74.8 (12.9) | 0.86 [0.80, 0.91] | 0.86 | 0.86 [0.80, 0.91] | 4.83 | 13.4 | 5.4 | -0.26 (SE 0.27), p = 0.339 |

| Variability by Aβ risk group | waveform type | N low Aβ risk | N high Aβ risk | ICC low Aβ risk | ICC high Aβ risk | SD across sessions, low Aβ risk, median [IQR] | SD across sessions, high Aβ risk, median [IQR] | Wilcoxon p val. | Residual SD, low Aβ risk | Residual SD, high Aβ risk | LRT p val. |
|---|---|---|---|---|---|---|---|---|---|---|---|
| | Mono. PA | 13 | 11 | 0.94 | 0.82 | 2.12 [2.12, 3.54] | 2.08 [1.47, 4.99] | 0.93 | 3.23 | 4.68 | 0.127 |
| | Biph. AP-PA | 30 | 29 | 0.83 | 0.89 | 3.54 [1.43, 4.88] | 2.83 [1.41, 3.41] | 0.387 | 4.41 | 4.36 | 0.932 |
| | Biph. PA-AP | 30 | 28 | 0.83 | 0.9 | 3.47 [2.01, 6.19] | 2.90 [1.72, 4.95] | 0.469 | 5.42 | 4.07 | 0.02 |